\documentclass[aps,prl,reprint,longbibliography,superscriptaddress,amsmath,amssymb]{revtex4-2}
\usepackage{graphicx}
\usepackage{bm}
\usepackage{xcolor}
\usepackage[colorlinks=true,linkcolor=blue,citecolor=blue,urlcolor=blue]{hyperref}

\newcommand{\dd}{\mathrm{d}}
\newcommand{\GK}{\mathrm{GK}}

\begin{document}

\title{Hidden thermostat resonance in nonequilibrium bulk viscosity}

\author{Hesam Arabzadeh}
\email{hacr6@missouri.edu}
\affiliation{Department of Chemistry, University of Missouri, Columbia, Missouri 65211-7600, USA}
\author{Brad Lee Holian}
\email{blhksh@gmail.com}
\affiliation{Theoretical Division, Los Alamos National Laboratory, Los Alamos, New Mexico 87545, USA (retired)}


\begin{abstract}
A Nos\'e--Hoover thermostat hides an oscillator, the Toda demon: with the heat capacity, it makes the temperature ring at $\Omega=\nu_T(3/c_v)^{1/2}$. Compression drives it. In cyclic-compression measurements of bulk viscosity the apparent viscosity resonates at $\Omega=\omega$, up to 136 times the Green--Kubo value, and vanishes at a lower rate set by the equation of state; in NPT runs the demon couples to the barostat and sets its damping. A theory built from equilibrium data predicts both. A barostat ring-down with the thermostat off removes the artifact.
\end{abstract}

\maketitle

Bulk viscosity $\eta_V$ measures the dissipation caused by a change of volume. It controls the absorption of sound, the structure of shock fronts and the damping of any compressive flow, and the Stokes hypothesis $\eta_V=0$ that is often used in its place is wrong for dense fluids~\cite{LandauLifshitz,SharmaKumarReview}. In real fluids much of it comes from slow internal degrees of freedom, such as molecular vibrations, that take up compression energy with a delay~\cite{LandauLifshitz}. In molecular simulation $\eta_V$ is also the hardest transport coefficient to obtain: the Green--Kubo (GK) integral of the pressure autocorrelation converges slowly and noisily~\cite{Hoover1980LJ,Meier2005}, which has motivated nonequilibrium (NEMD) methods that compress the fluid and measure the response directly~\cite{Hoover1980,PallaPierleoniCiccotti}.

The most direct of these is the cyclic compression of Hoover, Ladd, Hickman, and Holian~\cite{Hoover1980}: the periodic cell is dilated homogeneously at frequency $\omega$, and $\eta_V$ follows from the part of the pressure that lags the strain by a quarter cycle. In the original method the energy was allowed to rise during each cycle and the momenta were rescaled once per cycle. The other nonequilibrium routes follow the pressure relaxation after a sudden strain~\cite{Heyes1984,PallaPierleoniCiccotti} or drive a steady divergent flow~\cite{JungSchmid2016}. With today's codes the natural choice is a continuous thermostat, most often Nos\'e--Hoover (NH)~\cite{Nose1984,NoseJCP1984,Hoover1985,EvansHolian1985}, as for any driven steady state~\cite{EvansMorriss,ArabzadehHolian2026,ArabzadehHoover2025}, and every NPT simulation couples a thermostat to a barostat. The tacit assumption is that a thermostat is a passive heat sink. For shear flow this is justified~\cite{ArabzadehHolian2026MD}. In a homogeneous flow with velocity gradient $\nabla\mathbf u$ the energy changes as $\dot E=-V\,\mathsf P\!:\!\nabla\mathbf u$ minus the heat the thermostat removes. In shear only $(\nabla\mathbf u)_{xy}=\dot\gamma$ is nonzero and $P_{xy}$ vanishes at equilibrium, so $\dot E=V\eta\dot\gamma^2$: the fluid heats only at second order, the thermostat friction is $O(\dot\gamma^2)$, and NH, Gaussian-isothermal and Newtonian linear responses coincide~\cite{EvansHolian1985}. In a dilation $\nabla\mathbf u=(\dot\theta/3)\mathsf 1$, so $\mathsf P\!:\!\nabla\mathbf u=P\dot\theta$, and because the equilibrium pressure $P_0$ is not zero, $\dot E=-VP_0\dot\theta$ already at first order. This reversible work of compression heats the fluid at first order~\cite{Heyes1984}; the thermostat responds at first order, and through $(\partial P/\partial T)_V$ it changes the pressure at first order. A thermostat therefore enters the linear bulk response, acting on the reversible heat of compression rather than on the dissipated heat. Equilibrium GK estimates of $\eta_V$ in thermostatted runs are already known to depend on the thermostat~\cite{RoyDas2015,Hafner2022}. Yet NH dynamics is known to carry an oscillation of its own: coarse-grained over the atomic vibrations, the temperature and the NH friction exchange energy like a pseudoparticle in a Toda potential, the ``Toda demon'' of Holian, Voter, and Ravelo~\cite{HolianVoterRavelo1995}. Nos\'e derived a harmonic-oscillator approximation for his original time-scaling variable, which led to a recommendation for a thermostat temporal scale, namely, the time taken for a sound wave to travel the average distance between nearest neighbors~\cite{NoseJCP1984}. Holian \textit{et al.} recommended coupling at the Einstein frequency, and Valenzuela \textit{et al.} confirmed that the best equilibrium behavior lies in this intermediate range, with beats at weaker coupling~\cite{Valenzuela2014}. All of this concerns equilibrium.

Here we show that compression drives this demon. The thermostat then acts on the fluid exactly like a slow internal degree of freedom, a fictitious one, whose strength is fixed by thermodynamics, $K_S-K_T$, the difference between the adiabatic and isothermal bulk moduli. For NH it is an undamped oscillator, and the apparent bulk viscosity resonates at a thermostat rate fixed by the heat capacity alone, $\nu_T^*=\omega\sqrt{c_v/3}$, where it exceeds the GK value by up to a factor of 136. In NPT the same demon couples to the barostat, and the barostat damping is set by the thermostat rather than by $\eta_V$, also at commonly recommended settings. A linear-response theory built only from equilibrium data predicts all of this without adjustable parameters. Finally, letting the barostat ring down after a sudden isotropic compression, with the thermostat switched off, removes the demonic artifact and recovers the 1980 value of the bulk viscosity.

\textit{Method.}---We simulate inverse-twelfth-power soft spheres (SS), $\phi(r)=\epsilon(\sigma/r)^{12}$, at the reduced densities $x\equiv N\sigma^3/(\sqrt2V)=0.5$, 0.6 and 0.7 of Ref.~\cite{Hoover1980}, at $k_BT_0=\epsilon$, with $N=108$ (and up to 62\,500 at $x=0.7$). To test a potential with attractions we use the cubic-spline Lennard-Jones (LJ) fluid of Holian and Evans~\cite{HolianEvans1983} at $k_BT_0=2.75\epsilon$ ($N=108$) and at $k_BT_0=2\epsilon$ and four densities ($N=256$). Units are $m=\sigma=\epsilon=k_B=1$, and the time step is $0.001$. Each side of the cell is strained as $L_a=L_{a,0}e^{\epsilon(t)}$, $\epsilon=\zeta\sin\omega t$, so the volumetric strain is $\theta=\ln(V/V_0)=3\epsilon$. With peculiar momenta $\bm p_i$, the SLLOD equations of motion with NH friction $\xi$ are~\cite{EvansMorriss}
\begin{equation}
\dot{\bm r}_i=\frac{\bm p_i}{m}+\dot\epsilon\,\bm r_i,\quad
\dot{\bm p}_i=\bm F_i-(\dot\epsilon+\xi)\bm p_i,\quad
\dot\xi=\nu_T^2\Big(\frac{T}{T_0}-1\Big),
\label{eq:eom}
\end{equation}
where $T=\sum_ip_i^2/[(3N-3)mk_B]$ and $\nu_T$ is the thermostat rate. Writing the pressure response as $P'=-K'\theta-\eta\dot\theta$ and averaging over cycles gives
\begin{equation}
\eta_{\rm app}=-\frac{2\langle P\cos\omega t\rangle}{3\zeta\omega},\qquad K_{\rm app}=-\frac{2\langle P\sin\omega t\rangle}{3\zeta}.
\label{eq:est}
\end{equation}
The response must be linear, so we keep $\zeta$ small (0.001--0.02), since the driven temperature swing is amplified near the resonance~\cite{SM}. Runs last $10^7$ steps for SS at $N=108$. The reference is the GK value at the same frequency, $\eta_V^\GK(\omega)=(V/k_BT)\int_0^\infty\langle\delta P(t)\delta P(0)\rangle\cos\omega t\,\dd t$, from microcanonical (NVE) runs. A second code, LAMMPS~\cite{LAMMPS}, reproduces our results within statistical error with its own implementations of SLLOD and of each standard thermostat we test~\cite{SM}.

\begin{figure}[t]
\includegraphics[width=\columnwidth]{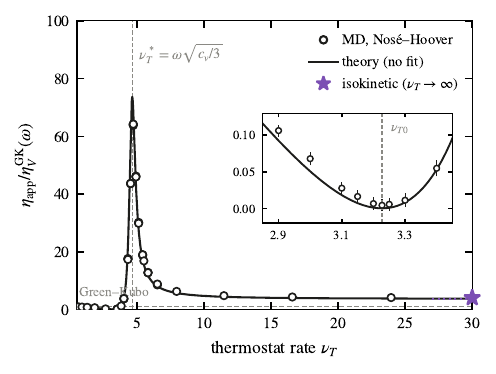}
\caption{Apparent bulk viscosity of Nos\'e--Hoover thermostatted cyclic compression, relative to the Green--Kubo value at the same frequency, against the thermostat rate $\nu_T$ (linear axes). SS, $x=0.7$, $N=108$, $\omega=5$, $\zeta=0.01$, $10^7$ steps per point (circles). Inset: runs at $\zeta=0.02$ around the predicted dissipation zero $\nu_{T0}$. Line: theory from equilibrium input, no fit (End Matter~A; code in~\cite{SM}, Sec.~S12). Star: isokinetic thermostat ($\nu_T\to\infty$; dotted: its theory value). Dashed: $\nu_T^*$, Eq.~\eqref{eq:res}. Near the peak this amplitude swings the temperature by up to 45\% and lowers the peak by about 7\% from its linear limit~\cite{SM}.}
\label{fig:intro}
\end{figure}

\begin{figure}[t]
\includegraphics[width=\columnwidth]{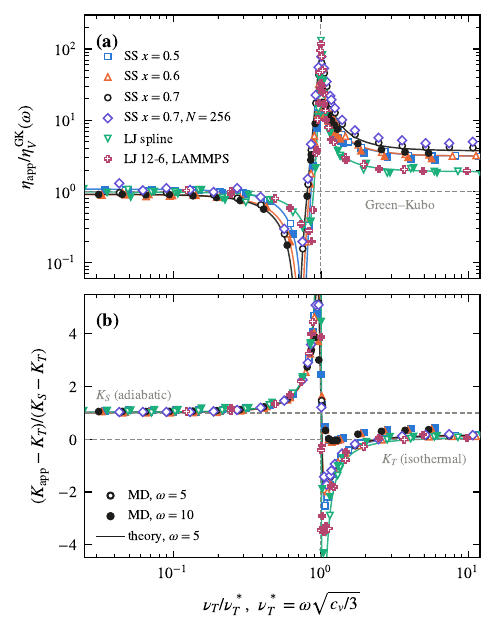}
\caption{Nos\'e--Hoover thermostatted cyclic compression. (a) $\eta_{\rm app}/\eta_V^\GK(\omega)$ and (b) in-phase modulus scaled between the isothermal ($K_T$, 0) and adiabatic ($K_S$, 1) limits, against the thermostat rate in units of $\nu_T^*=\omega\sqrt{c_v/3}$. Soft spheres (SS) at three densities and $N=256$, spline LJ ($N=108$, our code) and 12--6 LJ ($N=4000$, LAMMPS); open symbols $\omega=5$, filled $\omega=10$. LJ points are at linear amplitude; SS points at $\zeta=0.01$, which lowers the SS peaks by about 7\%. Lines: theory for $\omega=5$, no adjustable parameters.}
\label{fig:collapse}
\end{figure}

\textit{The resonance.}---Figure~\ref{fig:intro} shows the effect for SS at $x=0.7$, compressed at $\omega=5$ under NH: a weak thermostat reproduces the GK value, near $\nu_T=4.65$ the apparent viscosity jumps to 64 times that value, and a strong thermostat leaves it 4 times too large, at the isokinetic limit. Figure~\ref{fig:collapse}(a) shows every system and both frequencies against $\nu_T/\nu_T^*$, with $\nu_T^*=\omega\sqrt{c_v/3}$ derived below. For $\nu_T\ll\nu_T^*$ the GK value is reproduced. As $\nu_T$ increases, $\eta_{\rm app}$ first falls far below the GK value, nearly to zero (see below), then rises to a sharp peak at $\nu_T=\nu_T^*$, 50--136 times above it at $\omega=5$, and finally settles on a plateau 2--4 times above it. The in-phase modulus [Fig.~\ref{fig:collapse}(b)] shows what happens. A weak thermostat leaves the compression adiabatic, $K_{\rm app}=K_S$; a strong one makes it isothermal, $K_{\rm app}=K_T$. In between, $K_{\rm app}$ swings far above $K_S$ and then below $K_T$, the phase reversal of a driven oscillator passing through resonance. At linear amplitude the SS resonance does not depend on system size from $N=108$ to 62\,500: its position stays within 1\% of $\nu_T^*$ and its height is $17.0$ with a scatter of 0.3~\cite{SM}.

\textit{The driven Toda demon.}---Let $e=\frac32k_BT+u$ be the energy per particle, with $u$ the potential energy per particle. Equation~\eqref{eq:eom} gives the balance (exact up to the $O(1/N)$ difference between $3N-3$ and $3N$)
\begin{equation}
\dot e=-\frac{P}{n}\,\dot\theta-3k_BT\,\xi ,
\label{eq:first}
\end{equation}
with $n=N/V$: compression work and thermostat heat (the first law). If the exchange between kinetic and potential energy is fast compared with the drive, $u$ follows $T$ and $\theta$, and $\dot e=c_v\dot T+(\partial e/\partial\theta)_T\dot\theta$, where $c_v$ is the heat capacity per particle. The thermodynamic identity $(\partial E/\partial V)_T=T(\partial P/\partial T)_V-P$ gives $(\partial e/\partial\theta)_T=(T\beta-P)/n$, with $\beta=(\partial P/\partial T)_V$. Inserting this into Eq.~\eqref{eq:first}, the terms in $P\dot\theta$ cancel, and
\begin{equation}
c_v\dot T=-\frac{T\beta}{n}\,\dot\theta-3k_BT\,\xi .
\label{eq:adiab}
\end{equation}
Compression heats the fluid through the thermal pressure $T\beta$, not through $P$; the two coincide only for an ideal gas. Linearizing about $T_0$ (with $k_B=1$), differentiating once more and using $\dot\xi$ from Eq.~\eqref{eq:eom} gives
\begin{equation}
c_v\ddot T+3\nu_T^2\,(T-T_0)=-\frac{T_0\beta}{n}\,\ddot\theta .
\label{eq:osc}
\end{equation}
With the Gr\"uneisen parameter $\gamma_G=\beta/(nc_v)$ ($=2.09$ for our densest SS state), the drive is $-\gamma_Gc_vT_0\ddot\theta$: an adiabatic compression by $\theta$ heats the fluid by $-\gamma_GT_0\theta$ (MD: $-2.13\,\theta$; with $P$ in place of $T\beta$ it would be $-5.13\,\theta$~\cite{SM}). Without the drive this is the Toda demon in its linear regime: a harmonic oscillator for the temperature, with the NH feedback as restoring force and the heat capacity as inertia, at $\Omega=\nu_T\sqrt{3/c_v}$ [Eq.~(15) of Ref.~\cite{HolianVoterRavelo1995} for three dimensions]. Compression drives it through adiabatic heating, and it resonates when $\Omega=\omega$, i.e., at
\begin{equation}
\nu_T^*=\omega\sqrt{c_v/3}.
\label{eq:res}
\end{equation}
The pressure contains $\beta T$, so near resonance the large temperature swing appears as a large out-of-phase pressure, i.e., as a large apparent viscosity. Equation~\eqref{eq:res} contains no dynamics: with the measured $c_v$ it places every resonance we observed at $\nu_T/\nu_T^*=1$ to within about 2\% [Fig.~\ref{fig:collapse}(a)], for SS at three densities, LJ at six state points with two potentials, $N=108$--62\,500, two frequencies and two codes. The demon's damping comes only from the finite time of the kinetic--potential exchange, which also produces the intrinsic $\eta_V$; it sets the height of the peak.

The modulus follows by inserting $\delta T,\theta\propto e^{i\omega t}$ into Eq.~\eqref{eq:osc}: $(3\nu_T^2-c_v\omega^2)\,\delta T=(T_0\beta/n)\,\omega^2\theta$, so $\delta T=(T_0\beta/nc_v)\,\omega^2\theta/(\Omega^2-\omega^2)$. The pressure is $P'=\beta\,\delta T-K_T\theta\equiv-M\theta$, and with $K_S-K_T=T_0\beta^2/(nc_v)$ this gives $M=K_T+(K_S-K_T)\,\omega^2/(\omega^2-\Omega^2)$: a pole at $\Omega$, the demon. The same steps cover any thermostat that removes heat $\Theta(\omega)\,\delta T$ per particle at frequency $\omega$, with $\Theta=3\nu_T^2/(i\omega)$ for NH and $\Theta=\frac32\nu_T$ for a first-order thermostat that relaxes $T$ at rate $\nu_T$; from Eq.~\eqref{eq:adiab},
\begin{equation}
M(\omega)=K_T+(K_S-K_T)\,\frac{i\omega c_v}{i\omega c_v+\Theta(\omega)},
\label{eq:kernel}
\end{equation}
where $K_S-K_T=\gamma_G^2nc_vT_0$, with $\eta_{\rm app}=\mathrm{Im}\,M/\omega$ and $K_{\rm app}=\mathrm{Re}\,M$. For a first-order thermostat Eq.~\eqref{eq:kernel} is a single-relaxation-time (Debye) form, the same form that a slow internal mode gives in a real fluid~\cite{LandauLifshitz}: no resonance, but an excess viscosity of up to $(K_S-K_T)/2\omega$, which the MD reproduces~\cite{SM}. Without a thermostat, $M=K_S$; with an isokinetic constraint, $M=K_T$. The strength of the fictitious mode, $K_S-K_T=K_T(c_p/c_v-1)$, is purely thermodynamic: $K_S/K_T=1.25$ for our densest SS state and 1.70 for LJ, and nearly 1 for water near its density maximum. Chains of NH thermostats~\cite{Martyna1992} and stochastic schemes~\cite{Bussi2007} fall between these cases~\cite{SM}. The kinetic-moments thermostat of Hoover and Holian~\cite{HooverHolian1996} resonates at $\nu_T^*/\sqrt2$ and caps the driven temperature swing, so its result depends on amplitude and system size~\cite{SM}.

\textit{Quantitative theory.}---Equation~\eqref{eq:kernel} assumes that the potential energy follows the temperature instantly. End Matter~A relaxes this: the kinetic and potential energies are kept separate and exchange energy through a kernel $k(\omega)$ obtained, by Onsager regression, from the kinetic-temperature autocorrelation of the same NVE run that gives $\eta_V^\GK$. Every input is an equilibrium quantity, and nothing is fitted. At fixed $\omega$ the modulus has a single complex pole in $\nu_T^2$ [Eq.~\eqref{eq:closed}], whose width is set by the exchange time. For LJ a part of the configurational pressure relaxes outside the thermostat's reach and is added as a separate channel. The median deviation from MD over each scan is 1--8\% for SS and 8--9\% for LJ, resonance positions agree to 1--2\% and peak heights to about 10\%~\cite{SM}. The largest error, about 10\%, is on the strong-thermostat plateau.

\textit{A dissipation zero.}---Below the resonance the theory predicts that $\eta_{\rm app}$ vanishes exactly at $\nu_{T0}=\omega[1/2-n/(3A_u)]^{1/2}$, independent of $k(\omega)$ and $c_v$ (End Matter~A). There the thermostat supplies just the heat that keeps the configuration in equilibrium as it is compressed: for an inverse-power potential $r^{-p}$ the temperature follows $T\propto n^{p/3}$, the scaling under which the fluid is self-similar, the potential energy never lags, and nothing relaxes. For SS, $\nu_{T0}=\omega(5/12)^{1/2}$. MD places the minimum at $\nu_T=3.218\pm0.013$ and $6.443\pm0.010$ for $\omega=5$ and 10 (predicted 3.227 and 6.454), where $\eta_{\rm app}$ falls to $(0.5\pm0.1)\%$ of $\eta_V^\GK$ [Fig.~\ref{fig:intro}, inset], a residual consistent with zero when extrapolated to zero amplitude~\cite{SM}. A thermostat can thus make a fluid look almost inviscid, as well as a hundred times too viscous.

\begin{figure}[t]
\includegraphics[width=\columnwidth]{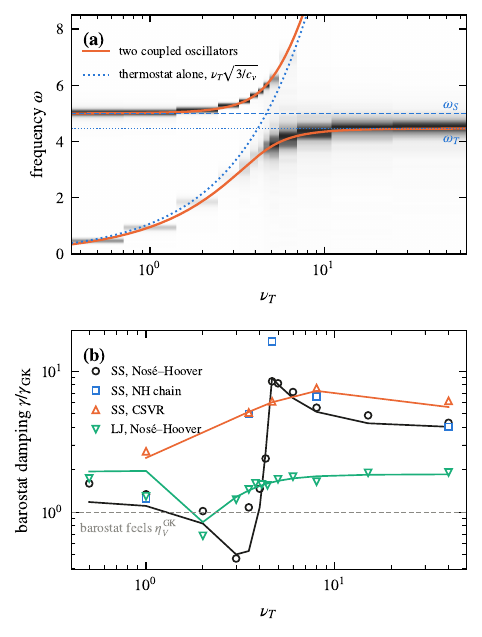}
\caption{NPT simulations with a Hoover barostat ($\nu_P=5$) and a thermostat at rate $\nu_T$. (a) MD strain spectra (grey scale, each column normalized), SS $x=0.7$, Nos\'e--Hoover, with the two-oscillator modes of Eq.~\eqref{eq:twoosc} (solid), the bare demon frequency $\Omega$ (dotted), and $\omega_S$, $\omega_T$ (dashed). (b) Barostat damping rate relative to $\gamma_\GK=A\eta_V^\GK/2$ (dashed: 1, the true viscosity; see text). Symbols: MD for SS with NH, an NH chain and stochastic velocity rescaling (CSVR), and LJ with NH; lines: theory fitted the same way (the NH chain has no line).}
\label{fig:npt}
\end{figure}

\textit{Barostats.}---The demon also acts when the volume is a dynamical variable. With a Hoover-type barostat~\cite{Hoover1986,MelchionnaCiccottiHolian1993} on each side of the cell, $\ddot\epsilon=(\nu_P^2/B)(P-P_0)V/V_0$, the volumetric strain obeys, to first order, $\ddot\theta=A(P-P_0)$ with $A=3\nu_P^2/B$. Here $B$ only sets the barostat's inertia; its restoring force comes from the fluid's equation of state, $P-P_0=\beta(T-T_0)-K_T\theta$, so
\begin{equation}
\ddot\theta+AK_T\,\theta=A\beta\,(T-T_0).
\label{eq:baro}
\end{equation}
Equations~\eqref{eq:osc} and \eqref{eq:baro} are two coupled oscillators, the demon (inertia $c_v$, spring $3\nu_T^2$) and the barostat (spring $AK_T$), coupled through adiabatic heating and the thermal pressure. Their normal-mode frequencies $\varpi$, with $\lambda=\varpi^2$, obey (End Matter~B)
\begin{equation}
\lambda^2-\big(\omega_S^2+\Omega^2\big)\lambda+\omega_T^2\Omega^2=0,
\label{eq:twoosc}
\end{equation}
with $\omega_{S,T}^2=AK_{S,T}$. A weak thermostat leaves the barostat ringing at its adiabatic frequency $\omega_S$; a strong one, at its isothermal frequency $\omega_T$. In between, the barostat and the demon repel instead of crossing: an avoided crossing whose gap is set by $K_S-K_T$. At $\Omega=\omega_S$ the two modes sit at $\Omega[1\pm(1-K_T/K_S)^{1/2}]^{1/2}$, i.e., $1.20\,\Omega$ and $0.74\,\Omega$ for SS. The strain spectra of NPT runs follow Eq.~\eqref{eq:twoosc} closely [Fig.~\ref{fig:npt}(a); $B=168$, $\nu_P=5$]: at $\nu_T=4.3$ it predicts 5.80 and MD gives 5.78. The full theory also gives the damping~\cite{SM}. The barostat damping is set by the thermostat rather than by $\eta_V$. Figure~\ref{fig:npt}(b) compares the damping rate $\gamma$ of a damped oscillator fitted to the strain autocorrelation of each equilibrium NPT run with $\gamma_\GK=A\eta_V^\GK/2$, the rate at which the fluid's own bulk viscosity alone would damp the barostat (End Matter~C;~\cite{SM}); near the crossing two modes share the weight, and the one-mode $\gamma$ is only nominal. For SS under NH the ratio is 1.6 at weak coupling, falls to 0.5 near $\nu_T\approx0.75\nu_T^*$, where the barostat is almost undamped and equilibrates slowly, rises to about 8 at the crossing, and stays at 4--5 for strong coupling. An NH chain gives a higher peak, stochastic velocity rescaling (first order) no dip, and LJ smaller deviations (0.7--2); the Martyna--Tobias--Klein barostat of LAMMPS~\cite{MTK1994} behaves the same way. The crossing is not exotic: with the damping times LAMMPS recommends (100 and 1000 time steps), an LJ liquid near its triple point ($n\sigma^3=0.844$, $k_BT=0.722\epsilon$) has $\Omega/\omega_S=0.91$, right at the crossing, and its slowest volume mode decays about 5 times more slowly than a barostat damped by $\eta_V^\GK$ would~\cite{SM}.

\begin{figure}[t]
\includegraphics[width=\columnwidth]{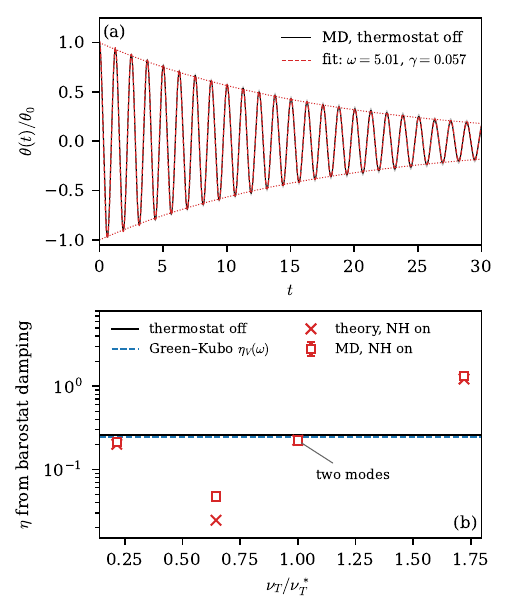}
\caption{Barostat ring-down after a sudden compression (SS, $x=0.7$, $N=108$, $\nu_P=5$, $B=168$). (a) Antisymmetric strain response, thermostat off during the ring-down, averaged over 400 kicks (grey: $\pm2$ standard errors), with a damped-oscillator fit and its envelope. (b) $\eta=2\gamma/A$ from the same fit against $\nu_T/\nu_T^*$ (ring frequency $\omega\approx5$). Squares: MD with NH on during the ring-down; crosses: theory (End Matter~A), no fit. Solid line: thermostat off ($0.257\pm0.006$); dashed: $\eta_V^\GK(\omega)=0.245$. At $\nu_T=\nu_T^*$ the response has two modes, and the one-mode fit is nominal.}
\label{fig:remedy}
\end{figure}

\textit{A thermostat-free measurement.}---If the demon is the problem, the cure is to switch it off while the measurement is made, as the once-per-cycle rescaling of Ref.~\cite{Hoover1980} effectively did. Measuring $\eta_V$ from the relaxation after a sudden strain goes back to Heyes, who integrated the pressure relaxation at fixed volume under velocity scaling at every step~\cite{Heyes1984}, an isokinetic constraint that our theory predicts biases $\eta_V$ upward (Fig.~\ref{fig:intro}, star); Palla, Pierleoni, and Ciccotti made the transient thermostat-free with an impulsive perturbation and recovered the GK value~\cite{PallaPierleoniCiccotti}. Here a barostat turns the transient into a damped oscillation. We compress equilibrium states suddenly and affinely by $\pm\theta_0$, let the barostat ring down with no thermostat, and fit the antisymmetric response with a damped oscillator whose damping rate is $\gamma\simeq A\eta_V(\omega)/2$ (End Matter~C). Figure~\ref{fig:remedy}(a) shows the averaged ring-down (SS, $x=0.7$, $N=108$). The ring frequency gives $K=56.2$, the adiabatic modulus ($K_S=55.9$, $K_T=44.6$), and the damping gives $\eta_V=0.257\pm0.006$ at $\omega=5$ and $0.231\pm0.004$ at $\omega=10$; Hoover \textit{et al.} found $0.22\pm0.01$ at $\omega=10$~\cite{Hoover1980}, and $\eta_V^\GK(\omega)=0.245$ and 0.239. With NH left on, as in an ordinary NPT run, the fitted damping measures the thermostat instead, from five times too low ($0.65\nu_T^*$) to five times too high ($1.7\nu_T^*$), and the theory follows it without fitting except near $0.65\nu_T^*$ [Fig.~\ref{fig:remedy}(b)]. One discrepancy remains open: cyclic compression with a weak NH thermostat gives $0.239\pm0.004$ at $\omega=5$ and $0.216\pm0.001$ at $\omega=10$, about 7\% below the ring-down at both frequencies; amplitude, time step, kick size and fit window do not explain it~\cite{SM}.

\textit{Conclusions.}---A thermostat is not a passive heat sink in a compressed fluid. It adds a fictitious internal mode of strength $K_S-K_T$ with the thermostat's own dynamics, and for Nos\'e--Hoover that mode is the Toda demon, which compression drives to resonance and which couples to any barostat. The effect is large wherever compression heats the fluid appreciably, as in simple liquids and dense gases. Three practical rules follow. To measure $\eta_V$ by cyclic compression, keep the NH rate well below $\nu_T^*=\omega\sqrt{c_v/3}$ (at $\nu_T\approx\nu_T^*/10$ our SS runs give $0.96\pm0.03$ of the GK value, at $\nu_T^*/5$ already $0.89\pm0.03$), or reset the energy once per cycle; the strong coupling that removes the demon's equilibrium symptoms, near the Einstein frequency~\cite{HolianVoterRavelo1995,Valenzuela2014}, still leaves $\eta_V$ 2--4 times too large. In NPT, the thermostat rate, not $\eta_V$, controls how fast volume fluctuations decay, and couplings near $\Omega\approx\omega_S$, which recommended settings can reach, leave the barostat either strongly damped or almost free. And a barostat ring-down with the thermostat off recovers $\eta_V(\omega)$ to within a few percent. Since all the inputs of the theory are equilibrium quantities, the thermostat's contribution can be predicted before a simulation is run.

\bibliography{refs}

\section*{End Matter}
\appendix

\section*{A. Linear theory with finite exchange}\label{app:theory}
Write $e=\frac32T+u$ ($k_B=1$) and split Eq.~\eqref{eq:first} into its kinetic and potential parts. Their exchange is the collisional power $J=\sum_i\bm F_i\!\cdot\!\bm p_i/(Nm)$, which we take as linear in the deviation of $u$ from equilibrium with the current $T$ and volume, $J=kX$, $X=u-c_UT-g\theta$, with $c_U=(\partial u/\partial T)_V=c_v-\frac32$ and $g=(\partial u/\partial\theta)_T$. With deviations $\propto e^{i\omega t}$ and the thermostat term $\Theta T$ of Eq.~\eqref{eq:kernel},
\begin{equation}
\begin{aligned}
\tfrac32 i\omega T&=-T_0i\omega\theta-\Theta T+k X,\\
i\omega u&=-a_ci\omega\theta-k X,\\
P'&=nT-nT_0\theta+A_uu+A_\theta\theta+p_\perp .
\end{aligned}
\label{eq:full}
\end{equation}
Here $a_c=p_{c0}/n$, with $p_c$ the configurational pressure, and $A_u$, $A_\theta$ project $p_c$ onto $u$ and $\theta$ (for SS, $p_c=4nu$ exactly); thermodynamics requires $\beta=n+A_uc_U$, $K_T=nT_0-A_ug-A_\theta$ and $T_0+a_c+g=T_0\beta/n$. All of them follow from five equilibrium runs around the state point~\cite{SM}. The theory has no free parameter, but it rests on approximations: linear response, a single exchange variable $X$, and the assumption that the exchange kernel measured in NVE still holds under the thermostat. The exchange kernel is not fitted either: applying Eq.~\eqref{eq:full} to a spontaneous fluctuation in an NVE run ($\theta=\Theta=0$) and invoking Onsager's regression hypothesis~\cite{Onsager1931,Zwanzig} gives
\begin{equation}
k(\omega)=\frac{3}{2c_v}\left[\frac{1}{\hat\phi(\omega)}-i\omega\right],\quad \hat\phi(\omega)=\int_0^\infty\phi(t)e^{-i\omega t}\dd t,
\label{eq:memory}
\end{equation}
where $\phi(t)$ is the normalized kinetic-temperature autocorrelation. A single exponential $\phi$ would give a constant rate; the measured $\phi$ is collisional, and its shape matters once $\omega\tau_K$ is no longer small ($\tau_K=\int\phi\,\dd t$). For LJ the remainder $p_\perp=\delta p_c-A_u\delta u$ relaxes on its own and adds $M_\perp=i\omega(V/T)\int_0^\infty\langle p_\perp(t)p_\perp(0)\rangle e^{-i\omega t}\dd t$ to $M$; for SS it vanishes.

\textit{Solution.} Set $\theta=1$ and $q=k/(i\omega+k)$. Solving the second of Eqs.~\eqref{eq:full} for $X$ (with $u=X+c_UT+g$) gives $X=-(1-q)[c_UT+a_c+g]$; inserting $kX=-i\omega q[c_UT+a_c+g]$ into the first gives
\begin{equation}
T=\frac{-i\omega\,[T_0+q(a_c+g)]}{i\omega\,c(\omega)+\Theta},\qquad c(\omega)=\tfrac32+q\,c_U,
\label{eq:Tsol}
\end{equation}
and $M=-P'=K_T-\beta T-A_uX+M_\perp$. Here $c(\omega)$ is the heat capacity the demon sees at frequency $\omega$: the potential part follows $T$ only partly and with a lag. Inserting $X$, $M=M_{\rm iso}+[A_u(1-q)c_U-\beta]\,T$, where $M_{\rm iso}=K_T+A_u(1-q)(a_c+g)+M_\perp$ is the isokinetic value ($T\equiv0$). Only $T$ depends on the thermostat. For NH, $\Theta=3\nu_T^2/(i\omega)$, and Eq.~\eqref{eq:Tsol} becomes $T=T|_{\nu_T=0}/(1-\nu_T^2/\nu_c^2)$, so
\begin{equation}
M(\nu_T)=M_{\rm iso}+\frac{M_0-M_{\rm iso}}{1-\nu_T^2/\nu_c^2},\qquad \nu_c^2=\frac{\omega^2c(\omega)}{3},
\label{eq:closed}
\end{equation}
with $M_0$ the thermostat-free modulus. With $c=c'(1-i\delta)$, $y=\nu_T^2/\bar\nu^2$, $\bar\nu^2=\omega^2c'/3$ (within 2\% of $\nu_T^{*2}$) and $Z=(M_0-M_{\rm iso})(1-i\delta)$,
\begin{equation}
\eta_{\rm app}=\eta_{\rm iso}+\frac{Z'\delta+Z''(1-y)}{\omega\,[(1-y)^2+\delta^2]}:
\label{eq:lorentz}
\end{equation}
a Lorentzian of height $Z'/(\omega\delta)$ and width $\approx\bar\nu\delta$ in $\nu_T$, plus a dispersive part that produces the minimum below the resonance. \textit{Dissipation zero.} Put $h=3\nu_T^2/\omega^2$ and use $a_c+g=T_0A_uc_U/n$; Eq.~\eqref{eq:Tsol} becomes $(c-h)\,T=-T_0(1+A_uc_Uq/n)$. If $h=3/2-n/A_u$, then $c-h=(n+A_uc_Uq)/A_u$ and $T=-(A_u/n)T_0$ for every $q$. This $T$ gives $X=-(1-q)[c_UT+a_c+g]=0$: the potential energy never lags, the exchange channel dissipates nothing, and $\eta_{\rm app}=\mathrm{Im}\,M_\perp/\omega$, which is zero for SS. The zero lies at
\begin{equation}
\nu_{T0}=\omega\Big(\frac12-\frac{n}{3A_u}\Big)^{1/2},
\label{eq:zero}
\end{equation}
independent of $k(\omega)$ and $c_v$. For an inverse-power potential $r^{-p}$, $p_c=(p/3)nu$, so $A_u=pn/3$, $\nu_{T0}=\omega(1/2-1/p)^{1/2}$, and $T=-(p/3)T_0\theta$, i.e., $T\propto n^{p/3}$: an affinely compressed configuration then has the same Boltzmann weight in the new state as in the old one. For LJ, $M_\perp$ keeps $\eta_{\rm app}$ finite at the minimum.

For SS at $x=0.7$, $\omega=5$: $k=16.81+1.50i$, $c=2.500-0.288i$ ($\delta=0.115$), $M_0=56.09+1.12i$, $M_{\rm iso}=46.35+4.53i$; the peak is $73.6\,\eta_V^\GK$ at $\nu_T=4.62$, and the plateaus are $0.91$ and $3.70\,\eta_V^\GK$ (Fig.~\ref{fig:intro}). The SM lists the code~\cite{SM}.

\section*{B. Two coupled oscillators}\label{app:baro}
For a free oscillation $\propto e^{i\varpi t}$, $\lambda=\varpi^2$, Eqs.~\eqref{eq:osc} and \eqref{eq:baro} read
\begin{equation}
(3\nu_T^2-c_v\lambda)\,\delta T=\frac{T_0\beta}{n}\,\lambda\,\theta,\qquad (AK_T-\lambda)\,\theta=A\beta\,\delta T .
\label{eq:EMbaro}
\end{equation}
Multiplying the two, cancelling $\delta T\,\theta$, dividing by $c_v$ and using $T_0\beta^2/(nc_v)=K_S-K_T$ gives $(\Omega^2-\lambda)(\omega_T^2-\lambda)=(\omega_S^2-\omega_T^2)\lambda$, which is Eq.~\eqref{eq:twoosc}. The bare frequencies cross at $\Omega=\omega_S$, where $\lambda_\pm=\Omega^2[1\pm(1-K_T/K_S)^{1/2}]$: the gap is set by $K_S-K_T$. With the factor $V/V_0$ the barostat is that of Melchionna, Ciccotti, and Holian~\cite{MelchionnaCiccottiHolian1993}. Their generalized enthalpy, written with the target pressure $P_0$,
\begin{equation}
H=E+P_0V+\tfrac12W\dot\epsilon^2+\tfrac32Nk_BT_0(\xi/\nu_T)^2,\qquad W=\frac{3BV_0}{\nu_P^2},
\label{eq:EMenthalpy}
\end{equation}
obeys $\dot H=-3Nk_BT_0\,\xi$: the work terms $-PV\dot\theta$, $P_0V\dot\theta$ and $(P-P_0)V\dot\theta$ cancel, and so does the thermostat heat $3Nk_BT\xi$. A bounded $H$ therefore requires $\langle\xi\rangle=0$, and $\langle\ddot\epsilon\rangle=0$ gives $\langle PV\rangle=P_0\langle V\rangle$. Our runs omit $V/V_0$, which changes only second-order terms~\cite{SM}.

\section*{C. Ring-down}\label{app:ring}
States are sampled every 10 time units from an equilibrium NPT run (NH at $\nu_T=1$, $B=168$). From each state the cell, the positions and the peculiar momenta are scaled affinely by $e^{\pm\theta_0/3}$ per side ($\theta_0=0.03$ or 0.06), and the barostat rings down for 50 time units with no thermostat. The antisymmetric part $[\theta(+)-\theta(-)]/2$ cancels the equilibrium fluctuation of the starting state at early times~\cite{CiccottiJacucciMcDonald1979} and all even-order terms. With $\Theta=0$ the barostat obeys $\ddot\theta=-AM\theta$ with the intrinsic modulus $M=K'(\varpi)+i\varpi\eta_V(\varpi)$. Treating $K'$ and $\eta_V$ as constant at the ring frequency, $\ddot\theta+A\eta_V\dot\theta+AK'\theta=0$. Its roots are $\lambda=-\gamma\pm i\varpi$ with $\gamma\simeq A\eta_V/2$ and $\varpi^2\simeq AK'-\gamma^2$, and with $\theta(0)=\theta_0$, $\dot\theta(0)=0$,
\begin{equation}
\theta(t)=\theta_0e^{-\gamma t}\big[\cos\varpi t+(\gamma/\varpi)\sin\varpi t\big],
\label{eq:EMring}
\end{equation}
so $\eta_V\simeq2\gamma/A$ and $K'\simeq(\varpi^2+\gamma^2)/A$. The ring frequency is set by $\nu_P$ ($\varpi\approx\sqrt{AK_S}$). We fit $t\ge1$, after the collisional transient. Applied to the theory's own ring-down, the fit returns its $\eta_V(\varpi)$ to 0.5\% at $\varpi=5$ and 1.5\% at $\varpi=10$. Example ($\nu_P=5$, $A=0.446$): $\varpi=5.01$, $\gamma=0.057$, so $\eta_V=0.255$ and $K'=56.2$. Errors are from bootstrap over kicks and a 20-block jackknife, which agree; the quoted values are weighted over runs with time steps 0.00025--0.001, both kick sizes and 200--1000 kicks. The same fit applied to the strain autocorrelation of an equilibrium NPT run gives the $\gamma$ of Fig.~\ref{fig:npt}(b), and $\gamma_\GK=A\eta_V^\GK/2$ is the value the fluid's own viscosity would give.

\end{document}


\title{Supplemental Material for ``Hidden thermostat resonance in nonequilibrium bulk viscosity''}
\author{Hesam Arabzadeh}
\affiliation{Department of Chemistry, University of Missouri, Columbia, Missouri 65211-7600, USA}
\author{Brad Lee Holian}
\affiliation{Theoretical Division, Los Alamos National Laboratory, Los Alamos, New Mexico 87545, USA (retired)}
\begin{abstract}
\ref{sec:sim}: simulation details. \ref{sec:inputs}: equilibrium inputs. \ref{sec:theory}: derivation of the theory, step by step. \ref{sec:memory}: the memory kernel. \ref{sec:pperp}: the $p_\perp$ channel. \ref{sec:baro}: barostat analysis. \ref{sec:robust}: robustness checks. \ref{sec:lammps}: LAMMPS. \ref{sec:settings}: recommended settings. \ref{sec:thermostats}: other thermostats, including the Hoover--Holian thermostat. \ref{sec:ringdown}: barostat ring-down. \ref{sec:code}: code for the theory curve of Fig.~1. Equations of the main text are cited as Eqs.~(1)--(9), those of its End Matter as Eqs.~(10)--(18), and those of this Supplement as Eq.~(S1), etc.
\end{abstract}
\maketitle

\section{Simulation details}\label{sec:sim}

\textit{Systems.}---Soft spheres (SS), $\phi(r)=\epsilon(\sigma/r)^{12}$, truncated at $r_c=1.5\sigma$, at Hoover's reduced densities $x=N\sigma^3/(\sqrt2V)=0.5,0.6,0.7$ and $k_BT_0=\epsilon$; $N=108$, and $N=256$--62\,500 at $x=0.7$. Spline Lennard-Jones (LJ) of Holian and Evans: the 12--6 potential in units of the pair-potential minimum $r_0=2^{1/6}\sigma$ for $r<r_s=(13/7)^{1/6}r_0$ (its inflection point), followed by the cubic $\phi_s+\phi_s'(r-r_s)+a(r-r_s)^3$ that brings potential and force to zero at $r_m=r_s-3\phi_s/(2\phi_s')=1.5475\,r_0$, with $a=-\phi_s'/[3(r_m-r_s)^2]$; $k_BT_0=2.75\epsilon$, $N=108$, same number density as SS $x=0.7$; and at $k_BT_0=2\epsilon$, $x=0.3$, 0.5, 0.7, 0.9, $N=256$. Verlet neighbor lists with skin $0.3$ (linked cells for large $N$). LAMMPS runs (Sec.~\ref{sec:lammps}): the same SS system, and the standard 12--6 LJ fluid cut and shifted at $2.5\sigma$, $n\sigma^3=0.7$, $k_BT_0=2.75\epsilon$, $N=4000$.

\textit{Integrator.}---Equation~(1) of the main text with time step $\Delta t=0.001$. Positions are advanced with the affine term, and the momentum update treats the combined friction $\xi+\dot\epsilon$ implicitly at the half step, $\bm p\leftarrow[\bm p(1-A)+\bm F\Delta t]/(1+A)$ with $A=\frac12(\xi+\dot\epsilon)\Delta t$. The box side follows $L_a=L_{a,0}e^{\epsilon(t)}$. For driven runs the time step is adjusted slightly so that each cycle contains an integer number of steps. The kinetic temperature uses $N_f=3N-3$ degrees of freedom.

\textit{Thermostats.}---The rate parameter is $\nu_T$ for all schemes:
\begin{itemize}\itemsep0pt
\item NH: $\dot\xi=\nu_T^2(T/T_0-1)$.
\item NH chain (length 3): Martyna--Klein--Tuckerman masses $Q_1=N_fk_BT_0/\nu_T^2$, $Q_{j\ge2}=k_BT_0/\nu_T^2$, so that $\dot\xi_1=\nu_T^2(T/T_0-1)-\xi_1\xi_2$, $\dot\xi_2=N_f\xi_1^2-\nu_T^2-\xi_2\xi_3$, $\dot\xi_3=\xi_2^2-\nu_T^2$.
\item Berendsen \cite{Berendsen1984}: velocities scaled every step by $\lambda=[1+\nu_T\Delta t(T_0/T-1)]^{1/2}$, i.e., $\dot T=\nu_T(T_0-T)$.
\item CSVR: the kinetic energy $K$ is updated by $\Delta K=(K_0-K)\nu_T\Delta t+2\sqrt{KK_0\nu_T\Delta t/N_f}\,\mathcal N(0,1)$ (Euler--Maruyama form of Bussi \textit{et al.}), $K_0=N_fk_BT_0/2$, then velocities are scaled.
\item Langevin: exact Ornstein--Uhlenbeck step on peculiar velocities with friction $\gamma=\nu_T/2$, so that the kinetic energy relaxes at rate $2\gamma=\nu_T$; the center-of-mass velocity is removed after each step.
\item Isokinetic: velocities rescaled every step to $T=T_0$.
\end{itemize}
In equilibrium all schemes give the target temperature; the kinetic-temperature variance relative to the canonical value $2T_0^2/N_f$ is $1.00\pm0.03$ for NH chain, CSVR and Langevin, 1.13 for NH ($N=108$), 0.38 for Berendsen, and 0 for isokinetic.

\textit{Driven runs.}---$\epsilon(t)=\zeta\sin\omega t$ on all three axes, burn-in 20 time units (50 for LJ). Soft spheres: $\zeta=0.01$; $N=108$: $10^7$ steps (7958 cycles at $\omega=5$); $N=256$: 400 cycles. LJ: $\zeta=0.01$ away from the resonance and, near it, a linear-amplitude scan (Sec.~\ref{sec:robust}) with 16000 cycles ($T_0=2.75$), 3000 cycles ($T_0=2$) and 600--1800 cycles (LAMMPS). The cycle averages $\langle P\cos\omega t\rangle$, $\langle P\sin\omega t\rangle$, the drive power and the thermostat heat are accumulated in blocks of 10 cycles; error bars are block standard errors. The pressure route [Eq.~(2)] and the energy route, $\eta_E=2\langle\text{power}\rangle/(9V\zeta^2\omega^2)$, agree to a median of 0.04\% (maximum 0.7\%) over all 264 NH runs. The code also splits the drive-phase pressure into kinetic and configurational parts (Sec.~\ref{sec:robust}).

\textit{Equilibrium runs.}---For each state point, five runs: base $(x,T_0)$, $(x,T_0\pm5\%)$ and $(x\pm2\%,T_0)$. Each has an NVT burn-in of 20 time units (velocity rescaling every 100 steps in the first half, NH afterward), then NVE production: 2000 time units for the base run, 800 for the others. In the base run the stress tensor, pressure, kinetic temperature, configurational pressure and potential energy are stored every 5 steps, and autocorrelations are computed to $t=2$ after exact mean subtraction.

\textit{NPT runs.}---Hoover-type barostat $\ddot\epsilon=(\nu_P^2/B)(P-P_0)$ on each axis, $\nu_P=5$, $B\approx3K_S$ ($B=52$, 97, 168 for SS $x=0.5$, 0.6, 0.7; $B=136$ for LJ), so that $\omega_S\approx\nu_P$. During the burn-in the volume is fixed and $P_0$ is set to the measured mean pressure; production is 3000 time units. The strain $\epsilon=\ln L_x$ is sampled every 50 steps and its autocorrelation computed to $t=40$.

\section{Equilibrium inputs}\label{sec:inputs}

All quantities per particle, $k_B=1$, $n=N/V$, $\theta=\ln V$. A linear least-squares fit of $P$, $E$, $U$ and $p_c$ in $(T-T_0,x-x_0)$ over the five runs gives $\beta=(\partial P/\partial T)_V$, $K_T=-(\partial P/\partial\theta)_T=x(\partial P/\partial x)_T$, $c_v=(\partial E/\partial T)_V/N$, $c_U=(\partial u/\partial T)_V$, $g=(\partial u/\partial\theta)_T$, and the configurational-pressure derivatives. The adiabatic modulus is $K_S=K_T+T_0\beta^2/(nc_v)$. Table~\ref{tab:thermo} lists the values.

\begin{table*}
\caption{Equilibrium inputs. $\eta$ and $\eta_V$: Green--Kubo shear and bulk viscosities ($\omega=0$). $\tau_K=\int\phi\,\dd t$. $\eta_\perp$: GK viscosity of the $p_\perp$ channel (Sec.~\ref{sec:pperp}).}
\label{tab:thermo}
\begin{ruledtabular}
\begin{tabular}{lccccccccccccc}
system & $n$ & $T_0$ & $P_0$ & $\beta$ & $K_T$ & $K_S$ & $c_v$ & $c_U$ & $g$ & $A_u$ & $\eta$ & $\eta_V$ & $\tau_K$\\
\hline
SS $x=0.5$ & 0.707 & 1 & 4.64 & 2.568 & 13.08 & 17.43 & 2.145 & 0.659 & $-3.00$ & 2.837 & 0.752 & 0.156 & 0.048\\
SS $x=0.6$ & 0.849 & 1 & 7.99 & 3.817 & 25.06 & 32.33 & 2.362 & 0.876 & $-5.02$ & 3.399 & 1.367 & 0.232 & 0.042\\
SS $x=0.7$ & 0.990 & 1 & 13.18 & 5.377 & 44.62 & 55.86 & 2.597 & 1.111 & $-7.89$ & 3.956 & 2.457 & 0.305 & 0.040\\
SS $x=0.7$, $N=256$ & 0.990 & 1 & 13.26 & 5.449 & 44.62 & 56.09 & 2.616 & 1.122 & $-7.94$ & 3.979 & 2.377 & 0.315 & 0.051\\
LJ & 0.990 & 2.75 & 8.46 & 3.591 & 25.81 & 43.78 & 1.993 & 0.507 & 1.52 & 5.141 & 1.555 & 0.714 & 0.023\\
\end{tabular}
\end{ruledtabular}
\end{table*}

For soft spheres the virial theorem for $r^{-12}$ gives $p_c=4nu$ exactly, so $A_u=4n$; the fitted values ($2.837$, $3.399$, $3.956$ against $4n=2.828$, $3.394$, $3.960$) confirm the fit. The sum $nT+p_c$ reproduces $P$ to within 0.8\% for every state. For LJ, $\eta_\perp=0.241$.

\section{The theory, step by step}\label{sec:theory}

\subsection{Exact energy balance}
Use Eq.~(1) with the same $\dot\epsilon$ on all axes, so $\dot\theta=3\dot\epsilon$, and $m=k_B=1$.

\textit{Kinetic energy.} $K=\sum_ip_i^2/2$. Then $\dot K=\sum_i\bm p_i\cdot\dot{\bm p}_i=\sum_i\bm p_i\cdot\bm F_i-(\dot\epsilon+\xi)\sum_ip_i^2=NJ-2(\dot\epsilon+\xi)K$, with $J\equiv N^{-1}\sum_i\bm F_i\cdot\bm p_i$. With $K=\frac32NT$:
\begin{equation}
\tfrac32\dot T=J-3(\dot\epsilon+\xi)T=J-(\dot\theta+3\xi)T.
\label{s:kin}
\end{equation}

\textit{Potential energy.} By the chain rule, $\dot U=\sum_i\nabla_iU\cdot\dot{\bm r}_i=-\sum_i\bm F_i\cdot(\bm p_i+\dot\epsilon\bm r_i)=-NJ-\dot\epsilon W$, with the virial $W=\sum_i\bm r_i\cdot\bm F_i$ (for pair forces in a periodic cell, $W=\sum_{i<j}\bm r_{ij}\cdot\bm F_{ij}$). With $p_c=W/(3V)$, $\dot\epsilon W=3\dot\epsilon Vp_c=\dot\theta Vp_c$. Dividing by $N$:
\begin{equation}
\dot u=-J-\dot\theta\,p_c/n .
\label{s:pot}
\end{equation}

\textit{Check (first law).} Adding Eqs.~\eqref{s:kin} and \eqref{s:pot}: $\frac{\dd}{\dd t}(\frac32T+u)=-\dot\theta(T+p_c/n)-3\xi T=-\dot\theta P/n-3\xi T$. This is the compression work $-P\dot V/N$ minus the heat removed by the thermostat.

\subsection{Linearization}
Write $T=T_0+\delta T$, $u=u_0+\delta u$, and keep first order in $\theta$, $\dot\theta$, $\xi$, $\delta T$, $\delta u$. The products $\dot\theta\,\delta T$ and $\xi\,\delta T$ are second order. From here on $T$ and $u$ denote the deviations:
\begin{equation}
\tfrac32\dot T=J-T_0\dot\theta-3T_0\xi,\qquad \dot u=-J-a_c\dot\theta,\qquad a_c\equiv p_{c0}/n .
\label{s:lin}
\end{equation}

\subsection{Closure of the exchange}
In internal equilibrium at the current kinetic temperature and volume, $u=c_UT+g\theta$, with $c_U=(\partial u/\partial T)_V$ and $g=(\partial u/\partial\theta)_T$. The thermodynamic identity $(\partial U/\partial V)_T=T(\partial P/\partial T)_V-P$ gives, per particle and with $\dd\theta=\dd V/V$, $g=(V/N)(\partial U/\partial V)_T=(T_0\beta-P_0)/n=T_0\beta/n-T_0-p_{c0}/n$, with $\beta=(\partial P/\partial T)_V$. Hence, with $a_c$ from Eq.~\eqref{s:lin},
\begin{equation}
a_c+g=T_0\beta/n-T_0 .
\label{s:ident}
\end{equation}
Define $X=u-c_UT-g\theta$. The general linear, causal closure is $J(t)=\int_0^tK(t-t')X(t')\dd t'$, or $\hat J=k(s)\hat X$ in Laplace space. A single relaxation time corresponds to $k=1/\tau$. $X>0$ means excess potential energy, which flows to the kinetic side, so $J>0$; the sign is consistent with Eq.~\eqref{s:kin}.

\subsection{Thermostat term}
Each thermostat enters Eq.~\eqref{s:lin} as $-\Theta(s)T$ in Laplace space:
\begin{itemize}\itemsep0pt
\item NH: $\dot\xi=\nu_T^2T/T_0$, so $\hat\xi=\nu_T^2\hat T/(T_0s)$ and $3T_0\hat\xi=(3\nu_T^2/s)\hat T$. Thus $\Theta=3\nu_T^2/s$.
\item First order: the thermostat contributes $\dot T|_{\rm th}=-\nu_TT$, i.e., $\frac32\dot T|_{\rm th}=-\frac32\nu_TT$. Thus $\Theta=\frac32\nu_T$.
\item None: $\Theta=0$. Isokinetic: $T\equiv0$, i.e., $\Theta\to\infty$.
\end{itemize}

\subsection{Pressure}
$P=nT+p_c$ (with $T$ the kinetic temperature). Kinetic part: $n=n_0e^{-\theta}$, so $\delta n=-n_0\theta$ and $\delta(nT)=n_0\delta T+T_0\delta n=nT-nT_0\theta$. Configurational part: project onto $u$ and $\theta$, $\delta p_c=A_uu+A_\theta\theta(+p_\perp)$. Requiring this to hold in internal equilibrium ($u=c_UT+g\theta$) for all $T$ and $\theta$:
$A_uc_UT+(A_ug+A_\theta)\theta=(\partial p_c/\partial T)_\theta T+(\partial p_c/\partial\theta)_T\theta$, so
\begin{equation}
A_u=\frac{(\partial p_c/\partial T)_\theta}{c_U},\qquad A_\theta=\Big(\frac{\partial p_c}{\partial\theta}\Big)_T-A_ug .
\label{s:A}
\end{equation}
Two consequences are used below:
$\beta=(\partial P/\partial T)_V=n+(\partial p_c/\partial T)_V=n+A_uc_U$, and $K_T=-(\partial P/\partial\theta)_T=nT_0-(\partial p_c/\partial\theta)_T=nT_0-A_\theta-A_ug$.

\subsection{Solution}
Laplace transform Eq.~\eqref{s:lin} with zero initial values and insert the closure and the thermostat term:
\[
\tfrac32sT=-T_0s\theta-\Theta T+kX,\qquad su=-a_cs\theta-kX .
\]
\emph{Step 1.} From the second equation, $su=-a_cs\theta-k(u-c_UT-g\theta)$, so $(s+k)u=kc_UT+(kg-a_cs)\theta$.\\
\emph{Step 2.} Insert $u$ into $X$:
$X=\dfrac{kc_UT+(kg-a_cs)\theta-(s+k)c_UT-(s+k)g\theta}{s+k}=-\dfrac{s\,[c_UT+(a_c+g)\theta]}{s+k}$.\\
\emph{Step 3.} With $q(s)\equiv k/(s+k)$: $kX=-sq[c_UT+(a_c+g)\theta]$. Insert into the first equation:
\begin{equation}
\Big[\tfrac32s+\Theta+sqc_U\Big]T=-s\big[T_0+q(a_c+g)\big]\theta .
\label{s:T}
\end{equation}
\emph{Step 4.} $u=qc_UT+[qg-(1-q)a_c]\theta$, from Step 1 with $s/(s+k)=1-q$.\\
\emph{Step 5.} $P'=nT-nT_0\theta+A_uu+A_\theta\theta\equiv-M(s)\theta$. Then $\eta_{\rm app}=\mathrm{Im}\,M(i\omega)/\omega$ and $K_{\rm app}=\mathrm{Re}\,M(i\omega)$. This is what the analysis code evaluates (with $k(s)$ from Sec.~\ref{sec:memory} and the $p_\perp$ term from Sec.~\ref{sec:pperp}); End Matter~A gives the same solution at $s=i\omega$ in compact form, Eqs.~(10)--(14).

\subsection{Fast exchange: Eqs.~(5)--(7)}
Fast exchange, $|s|\ll k$, means $q\to1$ and $u=c_UT+g\theta$ (Step 4). With $c_v=\frac32+c_U$ and Eq.~\eqref{s:ident}, Eq.~\eqref{s:T} becomes
\begin{equation}
(c_vs+\Theta)\,T=-s\,\frac{T_0\beta}{n}\,\theta ,
\label{s:fast}
\end{equation}
which for NH ($\Theta=3\nu_T^2/s$, multiplied by $s$) is Eq.~(5) in Laplace form. With $u=c_UT+g\theta$, $P'=(n+A_uc_U)T+(A_ug+A_\theta-nT_0)\theta=\beta T-K_T\theta$; inserting $T$ and using $K_S-K_T=T_0\beta^2/(nc_v)$ (from $K_S=K_Tc_p/c_v$, $c_p-c_v=T_0\beta^2/(nK_T)$) gives
\begin{equation}
M(s)=K_T+(K_S-K_T)\frac{c_vs}{c_vs+\Theta(s)},
\label{s:kernel}
\end{equation}
Eq.~(7). Without a thermostat $M=K_S$, with an isokinetic constraint $M=K_T$; both are real, so the intrinsic $\eta_V$ comes from finite $k$.

\emph{First order.} With $\Theta=\frac32\nu_T$ and $\tau_{\rm th}\equiv c_v/(\frac32\nu_T)=2c_v/(3\nu_T)$: $M=K_T+(K_S-K_T)\,s\tau_{\rm th}/(1+s\tau_{\rm th})$. At $s=i\omega$, $\dfrac{i\omega\tau_{\rm th}}{1+i\omega\tau_{\rm th}}=\dfrac{i\omega\tau_{\rm th}(1-i\omega\tau_{\rm th})}{1+\omega^2\tau_{\rm th}^2}=\dfrac{\omega^2\tau_{\rm th}^2+i\omega\tau_{\rm th}}{1+\omega^2\tau_{\rm th}^2}$, so
\begin{equation}
\eta_{\rm th}=\frac{\mathrm{Im}\,M}{\omega}=(K_S-K_T)\frac{\tau_{\rm th}}{1+\omega^2\tau_{\rm th}^2}.
\label{s:debye}
\end{equation}
This is maximal at $\omega\tau_{\rm th}=1$, i.e., $\nu_T=\frac23c_v\omega$, where it equals $(K_S-K_T)/2\omega$ (1.12 for SS $x=0.7$ at $\omega=5$). For weak coupling, $\omega\tau_{\rm th}\gg1$, $\eta_{\rm th}\approx(K_S-K_T)/(\omega^2\tau_{\rm th})=\frac32(K_S-K_T)\nu_T/(c_v\omega^2)$, which is linear in $\nu_T$.

\subsection{Closed-form plateaus (single $\tau$, $\omega\tau\ll1$)}
\emph{Strong thermostat.} $T=0$, so $u/\theta=(kg-a_cs)/(s+k)$ (Step 1). At $s=i\omega$, multiply numerator and denominator by $k-i\omega$: $\mathrm{Im}(u/\theta)=-k\omega(a_c+g)/(k^2+\omega^2)$. Then $\mathrm{Im}\,M=-A_u\mathrm{Im}(u/\theta)$, and dividing by $\omega$ with $k=1/\tau$:
\begin{equation}
\eta^{\nu_T\to\infty}=\frac{A_u(a_c+g)\,\tau}{1+\omega^2\tau^2}.
\end{equation}
\emph{No thermostat.} Put $\Theta=0$ and expand to first order in $\varepsilon=s\tau$, with $q=1-\varepsilon$. Let $B\equiv T_0\beta/n$ and $R\equiv a_c+g=B-T_0$. Equation~\eqref{s:T} divided by $s$ gives $T=-\theta(B-\varepsilon R)/(c_v-\varepsilon c_U)\approx-\theta[B+\varepsilon(Bc_U/c_v-R)]/c_v$. Write $T=T^{(0)}+\varepsilon T^{(1)}$ with $T^{(0)}=-B\theta/c_v$ and $T^{(1)}=\Delta\theta/c_v$, where $\Delta\equiv R-Bc_U/c_v$. Step 4 at first order gives $u^{(1)}=c_UT^{(1)}-c_UT^{(0)}-R\theta$. The first-order pressure is then
$P'^{(1)}=nT^{(1)}+A_uu^{(1)}=\beta T^{(1)}-A_u(c_UT^{(0)}+R\theta)=\beta\Delta\theta/c_v-A_u\Delta\theta=\Delta\theta(n-\tfrac32A_u)/c_v$,
where we used $\beta=n+A_uc_U$ and $c_v-c_U=\frac32$. Since $M=K_S-\varepsilon P'^{(1)}/\theta$ and $\varepsilon=i\omega\tau$, $\eta=\tau\Delta(\frac32A_u-n)/c_v$. Finally, $\Delta=B(1-c_U/c_v)-T_0=\frac32B/c_v-T_0$:
\begin{equation}
\eta^{\rm NVE}=\tau\,\frac{(\tfrac32A_u-n)(\tfrac32T_0\beta/n-T_0c_v)}{c_v^2}.
\end{equation}
\emph{Soft spheres.} $A_u=4n$ and $\beta=n(1+4c_U)$, so $\frac32A_u-n=5n$, $\frac32T_0\beta/n-T_0c_v=5T_0c_U$, and $a_c+g=4T_0c_U$. Hence $\eta^{\rm NVE}=25nT_0c_U\tau/c_v^2$, $\eta^{\infty}=16nT_0c_U\tau$, and
\begin{equation}
\eta^{\infty}/\eta^{\rm NVE}=\tfrac{16}{25}c_v^2 ,
\end{equation}
which gives 2.94, 3.57 and 4.32 for $x=0.5$, 0.6 and 0.7.

\section{The memory kernel}\label{sec:memory}
Consider a spontaneous fluctuation in an NVE run: no drive ($\theta=0$) and no thermostat ($\Theta=0$).
\begin{enumerate}\itemsep0pt
\item Eq.~\eqref{s:lin} gives $\frac32\dot T=J$ and $\dot u=-J$, so $\frac32T+u$ is constant and $u=-\frac32T$.
\item Then $X=u-c_UT=-(\frac32+c_U)T=-c_vT$.
\item Laplace transform with initial value $T(0)$: $\frac32[s\hat T-T(0)]=k\hat X=-kc_v\hat T$.
\item Solve: $\hat T/T(0)=[s+\frac{2c_v}{3}k(s)]^{-1}$.
\item Onsager's regression hypothesis: the average decay of a spontaneous fluctuation obeys the macroscopic linear law, so $\hat T/T(0)=\hat\phi(s)$, the Laplace transform of $\phi(t)=\langle\delta T(t)\delta T(0)\rangle/\langle\delta T^2\rangle$.
\item Therefore $k(s)=\frac{3}{2c_v}[1/\hat\phi(s)-s]$, which is Eq.~(11).
\end{enumerate}
An exponential $\phi=e^{-t/\tau_K}$ gives $k=3/(2c_v\tau_K)$, i.e., a single time $\tau=\frac23c_v\tau_K$ (``single $\tau$'' in Fig.~\ref{fig:S2}). Numerically, $\hat\phi$ is the trapezoidal transform of the measured $\phi$ to $t=2$, plus an exponential tail fitted to the last 20\% of the data. The measured $\phi$ is not exponential: for SS $x=0.7$, $\phi(\tau_K)=0.32$ (exponential: 0.37), and $\phi(2\tau_K)\approx0$, slightly negative (exponential: 0.14).

\section{The $p_\perp$ channel}\label{sec:pperp}
For a configurational observable $A$ in the canonical ensemble, $\partial\langle A\rangle/\partial T=\langle\delta A\,\delta U\rangle/(k_BT^2)$. Hence $\langle\delta p_c\,\delta U\rangle=k_BT^2(\partial p_c/\partial T)_V$ and $\langle\delta U^2\rangle=k_BT^2Nc_U$. The least-squares slope of $\delta p_c$ on $\delta u=\delta U/N$ is $N\langle\delta p_c\delta U\rangle/\langle\delta U^2\rangle=(\partial p_c/\partial T)_V/c_U=A_u$. The residual $p_\perp=\delta p_c-A_u\delta u$ is therefore uncorrelated with $u$ at equal times. We assume it relaxes independently and does not couple to $T$; it then adds to $M(s)$ a viscoelastic term with relaxation modulus $(V/k_BT)C_\perp(t)$:
\begin{equation}
\begin{aligned}
M_\perp(s)&=s\,\frac{V}{k_BT}\int_0^\infty C_\perp(t)e^{-st}\dd t,\\
C_\perp&=C_{p_cp_c}-2A_uC_{p_cu}+A_u^2C_{uu}.
\end{aligned}
\end{equation}
$M_\perp(0)=0$, so the static moduli are unchanged. The three correlations are measured in the NVE base run. For soft spheres $C_\perp\equiv0$ (numerically $\eta_\perp=10^{-5}$). For LJ, $\eta_\perp(0)=0.241$; the memory theory gives 0.488 in the NVE limit, and the sum, 0.729, agrees with $\eta_V^\GK=0.714$.

\section{Barostat analysis}\label{sec:baro}
\subsection{Two coupled oscillators}
To first order ($V/V_0=1$) the barostat obeys $\ddot\theta=A(P-P_0)$, $A=3\nu_P^2/B$, and with $P-P_0=\beta\,\delta T-K_T\theta$ this is Eq.~(8). Together with Eq.~(5) it gives the characteristic equation, Eq.~(9), derived step by step in End Matter~B. Its roots are
\[
\lambda_\pm=\tfrac12\Big[\omega_S^2+\Omega^2\pm\sqrt{(\omega_S^2+\Omega^2)^2-4\omega_T^2\Omega^2}\Big].
\]
\textit{Limits.} Weak thermostat ($\Omega\to0$): $\lambda_+=\omega_S^2$, the barostat at the adiabatic modulus, and $\lambda_-\to0$. Strong thermostat ($\Omega\to\infty$): $\lambda_-=\omega_T^2$, the barostat at the isothermal modulus, and $\lambda_+\to\Omega^2$, the demon. At $\Omega=\omega_S$ the roots are $\lambda_\pm=\Omega^2[1\pm(1-K_T/K_S)^{1/2}]$: the two branches do not cross, and their separation is set by $K_S-K_T$. Without the isothermal spring ($K_T\to0$) the lower branch would go to zero frequency and there would be no avoided crossing.

For SS $x=0.7$, $B=168$, $\nu_P=5$: $\omega_S=4.99$, $\omega_T=4.46$, and at the crossing the branches are $1.20\,\Omega$ and $0.74\,\Omega$. The barostat-branch frequency predicted by Eq.~(9), compared with a damped-oscillator fit to MD, is:

\begin{center}\small
\begin{tabular}{lccccccc}
\hline\hline
$\nu_T$ & 0.5 & 2 & 3 & 4.3 & 4.65 & 8 & 40\\
\hline
Eq.~(9) & 5.00 & 5.10 & 5.28 & 5.80 & 3.71 & 4.28 & 4.46\\
MD & 5.01 & 5.10 & 5.27 & 5.78 & 3.82 & 4.35 & 4.52\\
\hline\hline
\end{tabular}
\end{center}

\textit{The NPT ensemble.} With the factor $V/V_0$ these are the equations of Melchionna, Ciccotti and Holian; End Matter~B shows that their generalized enthalpy obeys $\dot H=-3Nk_BT_0\xi$, so $\langle\xi\rangle=0$ and $\langle PV\rangle=P_0\langle V\rangle$. Their barostat mass $3Nk_BT_0/\nu_P^2$ corresponds to $B=nk_BT_0$. Our runs omit $V/V_0$; the two forms differ only at second order in $\theta$, so Eqs.~(8) and (9) are the same for both.

\subsection{Strain autocorrelation by Onsager regression}
Write the barostat as $\ddot\epsilon=a(P-P_0)$ per axis, $a=\nu_P^2/B$ (so $A=3a$). $C(t)/C(0)$ for $\epsilon$ is the average relaxation from a state with strain $\epsilon_0$, at rest ($\dot\epsilon=0$), with $T=T_0$ and $\xi=0$, and with $u$ in equilibrium with that strain. ($T$ and $\epsilon$ are uncorrelated in the NPT ensemble; $u$ and $\epsilon$ are not.) In that state $P'=-K_T\theta_0$, and the subsequent change $\theta-\theta_0$ acts through $M$:
$\hat P=-K_T\theta_0/s-M(s)(\hat\theta-\theta_0/s)$.
Insert into $s^2\hat\epsilon-s\epsilon_0=a\hat P$ with $\theta=3\epsilon$:
$s^2\hat\epsilon-s\epsilon_0=-3aK_T\epsilon_0/s-3aM\hat\epsilon+3aM\epsilon_0/s$. Collecting terms in $\hat\epsilon$:
\begin{equation}
\frac{\hat C(s)}{C(0)}=\frac{\hat\epsilon}{\epsilon_0}=\frac{s+3a[M(s)-K_T]/s}{s^2+3aM(s)} .
\end{equation}
Here $M(s)$ is the full modulus of Sec.~\ref{sec:theory} (memory kernel and $p_\perp$), and $K_T$ is taken from the same inputs for consistency. The inverse transform is computed along $\mathrm{Re}\,s=0.3$ up to $\mathrm{Im}\,s=600$ (step 0.005), after subtracting the $1/(s+1)$ large-$s$ tail analytically. For a single relaxation time the result agrees with the exact eigenvector solution of the five linear equations to $5\times10^{-4}$.

\subsection{Damping fits and volume fluctuations}
Figure~3(b) of the main text uses a fit of $C(t)=e^{-\gamma t}[\cos\omega_0t+(\gamma/\omega_0)\sin\omega_0t]$ over $t\le40$, applied identically to MD and theory. Near the avoided crossing the signal contains two modes and the fit is only indicative; the spectra of Fig.~3(a) are the primary comparison. The NPT ensemble requires $\langle\delta V^2\rangle=k_BTV/K_T$, i.e., $\mathrm{var}(\ln L_x)=k_BT/(9VK_T)$. The ratio of measured to required variance is $1.0\pm0.1$ in all runs except SS with NH near $\nu_T=3.5$: there it is 0.73 after $3\times10^6$ steps and 0.93 after $3\times10^7$. The barostat is almost undamped at that coupling and starts each run at rest, so it heats up to equipartition slowly. With CSVR or the NH chain the ratio is 1.00--1.10 at all $\nu_T$.

\section{Robustness and additional figures}\label{sec:robust}

\begin{figure}[t]
\includegraphics[width=0.8\columnwidth]{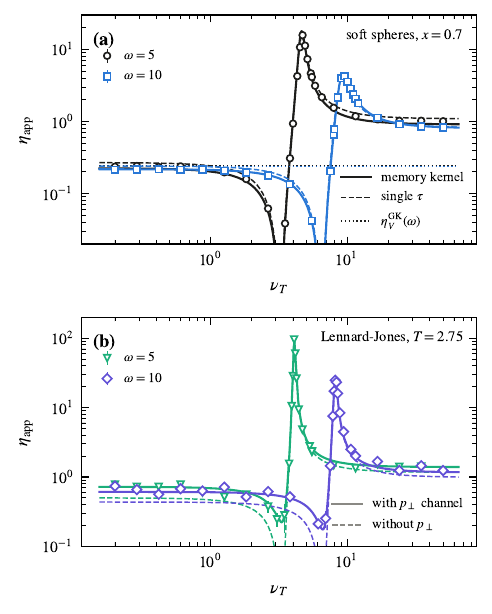}
\caption{Theory checks. (a) SS $x=0.7$ at $\omega=5$ and 10: memory kernel (solid) and single relaxation time (dashed); dotted: $\eta_V^\GK(\omega)$. (b) Spline LJ at $\omega=5$ and 10 (linear-response runs): memory theory with (solid) and without (dashed) the $p_\perp$ channel.}
\label{fig:S2}
\end{figure}

\textit{Theory checks.} Figure~\ref{fig:S2} compares the memory kernel with a single relaxation time for SS $x=0.7$ at $\omega=5$ and 10, and the LJ theory with and without $p_\perp$. Median deviations of the memory theory per scan: SS $x=0.5$: 2.9\%, 2.5\%; $x=0.6$: 1.7\%, 1.2\%; $x=0.7$: 7.7\%, 2.1\% (at $\omega=5$, 10); $N=256$: 6.3\%; LJ with $p_\perp$, linear-response runs only: 7.8\%, 9.0\% (without: 13.4\%, 20.0\%); LAMMPS 12--6 LJ: 9.3\%, 12.9\%. The single-$\tau$ theory gives 8--12\% for SS at $\omega=10$. Resonance positions (MD, three-point parabola in $\ln\nu_T$; memory theory):

\begin{center}\small
\begin{tabular}{lccc}
\hline\hline
system, $\omega$ & MD & theory & $\omega\sqrt{c_v/3}$\\
\hline
SS $x=0.5$, 5 & 4.272 & 4.242 & 4.228\\
SS $x=0.6$, 5 & 4.499 & 4.436 & 4.437\\
SS $x=0.7$, 5 & 4.702 & 4.624 & 4.652\\
SS $x=0.5$, 10 & 8.587 & 8.506 & 8.456\\
SS $x=0.6$, 10 & 8.988 & 8.862 & 8.873\\
SS $x=0.7$, 10 & 9.373 & 9.292 & 9.304\\
LJ, 5 & 4.087 & 4.088 & 4.075\\
LJ, 10 & 8.203 & 8.148 & 8.151\\
LJ 12--6 (LAMMPS), 5.027 & 4.093 & 4.085 & 4.092\\
LJ 12--6 (LAMMPS), 9.973 & 8.108 & 8.100 & 8.119\\
\hline\hline
\end{tabular}
\end{center}

\textit{Amplitude.} At $\nu_T=1$ the results for $\zeta=0.005$, 0.01 and 0.02 agree within error (SS $x=0.7$: $0.193\pm0.015$, $0.212\pm0.007$, $0.214\pm0.003$). At the resonance ($\nu_T=4.7$), $\zeta=0.01$ is 4\% below $\zeta=0.005$ ($15.8$ vs $16.4$) and 7\% below the linear limit (17.0, see System size), and $\zeta=0.02$ is clearly nonlinear (12.6). LJ resonates much more sharply and saturates at $\zeta=0.01$: spline LJ at $\nu_T=4.15$ gives 33, 80 and 12 for $\zeta=0.01$, 0.005 and 0.02, against a linear peak of 96; LAMMPS 12--6 LJ at $\nu_T=4.1$ gives 63, 68, 64 and 17 at driven temperature swings $|\delta T|/T_0=0.04$, 0.15, 0.36 and 0.79. The swing is the cycle-averaged amplitude of $T$ at the drive frequency, $2|\langle T e^{i\omega t}\rangle|/T_0$, recorded for every run. For the LJ resonance scans we choose $\zeta$ per run so that the swing predicted by the theory [Eq.~(12)], $3\zeta|\hat T/\hat\theta|/T_0$, equals 0.03 ($\zeta=2\times10^{-4}$--$10^{-2}$, more cycles at small $\zeta$). The measured swings are 0.028--0.035, and the theory's temperature response is therefore accurate to about 10\%. We use runs with a measured swing below 0.1; the weak-coupling runs at $\zeta=0.01$ swing adiabatically by 5--6\% and are linear.

\textit{Lennard-Jones states.} Spline LJ at $k_BT_0=2$ ($N=256$), NH resonance at linear amplitude and CSVR scan at $\zeta=0.01$, $\omega=5$, are listed in Table~\ref{tab:ljstates}.

\begin{table*}[t]\small
\caption{Spline LJ at $k_BT_0=2$, $N=256$, $\omega=5$.}\label{tab:ljstates}
\begin{center}
\begin{tabular}{lcccccc}
\hline\hline
$x$ & $c_v$ & $K_S/K_T$ & $\omega\sqrt{c_v/3}$ & NH peak (MD / theory) & peak$/\eta_V^\GK$ & CSVR max excess / $(K_S-K_T)/2\omega$\\
\hline
0.3 & 1.721 & 2.08 & 3.787 & 3.706 / 3.729 & 49 & 0.145 / 0.154\\
0.5 & 1.822 & 2.09 & 3.896 & 3.885 / 3.869 & 52 & 0.509 / 0.525\\
0.7 & 2.047 & 1.79 & 4.131 & 4.139 / 4.122 & 86 & 1.662 / 1.532\\
0.9 & 2.483 & 1.53 & 4.549 & 4.515 / 4.552 & 136 & 3.884 / 3.689\\
\hline\hline
\end{tabular}
\end{center}
\end{table*}

\begin{figure}[t]
\includegraphics[width=0.8\columnwidth]{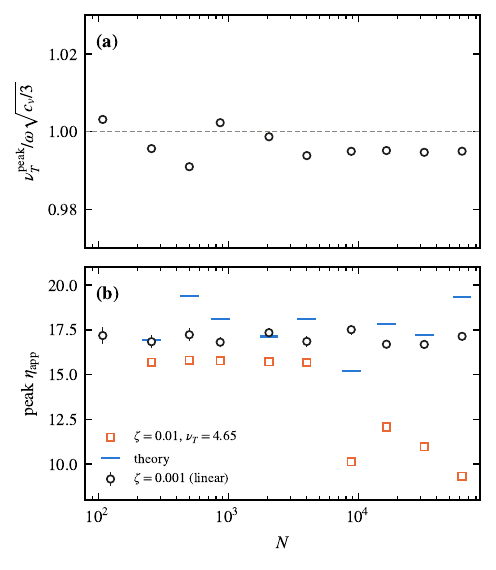}
\caption{System size, SS $x=0.7$, $\omega=5$. (a) MD resonance position at linear amplitude ($\zeta=0.001$) relative to $\omega\sqrt{c_v/3}$. (b) Peak $\eta_{\rm app}$: linear amplitude (circles), $\zeta=0.01$ at $\nu_T=4.65$ (squares), and theory with each $N$'s own equilibrium inputs (bars).}
\label{fig:S5}
\end{figure}

\textit{System size.} Figure~\ref{fig:S5} shows SS $x=0.7$, $\omega=5$, for $N=108$ to 62\,500 (equilibrium base runs of $\max(200,\,2000\times108/N)$ time units; driven runs of 8000 cycles at $N=108$ down to 200 cycles at $N=62\,500$). At $\zeta=0.001$ (temperature swing $0.048$--$0.050\,T_0$, five $\nu_T$ between 4.3 and 5.0) the peak position is $(0.991$--$1.003)\,\omega\sqrt{c_v/3}$ and the peak height is $16.98\pm0.07$ (inverse-variance mean; standard deviation over $N$: 0.29; $\chi^2=14$ for 9 degrees of freedom). The theory gives $17.7\pm1.3$; its scatter over $N$ comes from the short equilibrium runs at large $N$, from which the exchange kernel is taken. At $\zeta=0.01$ the peak value (at $\nu_T=4.65$) is $15.7\pm0.1$ for $N\le4000$ but 9--12 for $N\ge8788$, with a smaller temperature swing (0.27--0.36 against 0.46). The nonlinear saturation therefore depends on $N$; a direct test at $N=8788$, $\nu_T=4.65$ gives $\eta_{\rm app}=10.5\pm0.4$ at $\zeta=0.01$ and $16.8\pm0.3$ at $\zeta=0.002$. Away from the resonance all $N$ agree within error at $\zeta=0.01$ (e.g., $\eta_{\rm app}=0.97\pm0.01$ at $\nu_T=4$ and $0.99\pm0.01$ at $\nu_T=30$).

\textit{Geometry.} Uniaxial driving, which measures $\eta_V+\frac43\eta$, places the resonance at the same $\nu_T$ to within 2\% (MD: 4.20, 4.50, 4.69 for $x=0.5$, 0.6, 0.7).

\textit{Mechanism, directly from MD.} The out-of-phase drive pressure splits exactly into kinetic ($nT$) and configurational ($p_c$) parts. Away from resonance essentially all of it is configurational, i.e., the lag of $u$; near resonance the kinetic part becomes comparable, because $T$ itself oscillates strongly.

\textit{Berendsen.} At $\nu_T=30$ the potential energy per particle in successive windows of 630 time units is 3.08, 3.08, 3.09, 3.08, 2.90, 1.91, while $T=1.000$ throughout and the kinetic-temperature variance falls from 0.17 to 0.01 of the canonical value. CSVR under identical conditions stays at 3.09. This is the flying-ice-cube instability \cite{Harvey1998}. Berendsen results for $\nu_T\ge5$ are therefore excluded; for $\nu_T\le3$ they agree with CSVR.


\textit{Dissipation zero.} End Matter~A predicts $\eta_{\rm app}=0$ at $\nu_{T0}=\omega[1/2-n/(3A_u)]^{1/2}$, i.e., 3.2272 ($\omega=5$) and 6.4543 ($\omega=10$) for SS $x=0.7$ with the measured $n/A_u=0.25025$ (0.25 for an untruncated $r^{-12}$ potential). Theory: $\eta_{\rm app}/\eta_V^\GK=0.09$, 0.05, 0.018, 0.007, 0.001, 0, 0.001, 0.008, 0.05 at $\nu_T=2.9$, 3.0, 3.1, 3.15, 3.2, 3.2272, 3.25, 3.3, 3.4 ($\omega=5$), and the same values at twice these rates for $\omega=10$. We ran these rates at $N=108$, $\zeta=0.02$, $10^7$ steps each (8000 cycles at $\omega=5$, 16\,000 at $\omega=10$), with a second seed and $\zeta=0.01$ and 0.04 at $\nu_{T0}$. The driven temperature swing is 0.20--0.26 at $\zeta=0.02$. Table~\ref{tab:zero} lists the results. A weighted quadratic fit near the minimum places it at $3.218\pm0.013$ ($\omega=5$) and $6.443\pm0.010$ ($\omega=10$), 0.3\% and 0.2\% below the prediction and within one standard error. At $\nu_{T0}$, $\eta_{\rm app}/\eta_V^\GK$ grows with amplitude; a fit $a+b\zeta^2$ gives $a=0.003\pm0.003$ ($\omega=10$) and $0.002\pm0.010$ ($\omega=5$), consistent with zero. Away from the minimum MD lies 0.01--0.017 above the theory at $\zeta=0.02$, the size of the theory's error on the weak-thermostat plateau. One run ($\omega=5$, $\nu_{T0}$, seed 201) has a standard error five times the others; its value agrees with the repeat.

\begin{table}[b]\footnotesize
\caption{Runs around the dissipation zero (SS $x=0.7$, $N=108$, NH). $\eta_{\rm app}/\eta_V^\GK(\omega)$, MD $\pm$ standard error (repeats combined by inverse-variance weighting) and theory; $\eta_V^\GK=0.2453$ ($\omega=5$), 0.2387 ($\omega=10$). At $\nu_{T0}$, $\zeta=0.01$ and 0.04 give $0.004\pm0.018$ and $0.010\pm0.005$ ($\omega=5$), $0.003\pm0.007$ and $0.008\pm0.002$ ($\omega=10$).}\label{tab:zero}
\begin{ruledtabular}
\setlength{\tabcolsep}{3pt}\begin{tabular}{cccccc}
\multicolumn{3}{c}{$\omega=5$} & \multicolumn{3}{c}{$\omega=10$}\\
$\nu_T$ & MD & theory & $\nu_T$ & MD & theory\\
\hline
2.9 & $0.106\pm0.008$ & 0.093 & 5.8 & $0.110\pm0.003$ & 0.094\\
3.0 & $0.068\pm0.009$ & 0.051 & 6.0 & $0.064\pm0.003$ & 0.052\\
3.1 & $0.028\pm0.009$ & 0.018 & 6.2 & $0.027\pm0.003$ & 0.018\\
3.15 & $0.016\pm0.009$ & 0.007 & 6.3 & $0.014\pm0.003$ & 0.007\\
3.2 & $0.007\pm0.008$ & 0.001 & 6.4 & $0.007\pm0.003$ & 0.001\\
3.2272 & $0.004\pm0.008$ & 0 & 6.4543 & $0.004\pm0.002$ & 0\\
3.25 & $0.006\pm0.009$ & 0.001 & 6.5 & $0.005\pm0.004$ & 0.001\\
3.3 & $0.011\pm0.009$ & 0.008 & 6.6 & $0.009\pm0.004$ & 0.008\\
3.4 & $0.055\pm0.011$ & 0.053 & 6.8 & $0.048\pm0.004$ & 0.054\\
\end{tabular}
\end{ruledtabular}
\end{table}

\section{Independent check with LAMMPS}\label{sec:lammps}
\textit{Setup.} Cyclic compression in LAMMPS uses \texttt{fix deform} with style \texttt{wiggle} on $x$, $y$ and $z$ (box updated with the positions, \texttt{N}~$=0$), $L(t)=L_0(1+\zeta\sin\omega t)$, which differs from $L_0e^{\zeta\sin\omega t}$ only at order $\zeta^2$, together with \texttt{fix nvt/sllod}, which integrates the SLLOD equations, Eq.~(1). Velocities must be stored as peculiar velocities (\texttt{peculiar yes}, \texttt{remap none}). With the default lab-frame storage, $\eta_{\rm app}$ away from the resonance came out about 0.06--0.12 too large for SS and 0.1 for LJ, independent of the time step; with peculiar velocities the two codes agree. Pressure is computed from peculiar velocities. Mapping of the thermostats (checked in the LAMMPS source): NH, \texttt{nvt/sllod} with \texttt{tchain 1} and \texttt{Tdamp}~$=1/\nu_T$ ($\dot\xi=\nu_T^2(T/T_0-1)$); NH chain, \texttt{tchain 3}; Berendsen, \texttt{temp/berendsen} with \texttt{Tdamp}~$=1/\nu_T$; CSVR, \texttt{temp/csvr} with \texttt{Tdamp}~$=1/\nu_T$; Langevin, \texttt{langevin} with \texttt{damp}~$=2/\nu_T$ ($\gamma=\nu_T/2$) and \texttt{zero yes}; isokinetic, \texttt{temp/rescale} every step. For the last four the NH coupling of \texttt{nvt/sllod} is switched off (\texttt{Tdamp}~$=10^6$). The potential $r^{-12}$ is built exactly as \texttt{lj/cut} ($\epsilon/4$) overlaid with \texttt{buck} ($A=0$, $C=-1$).

\textit{Agreement (SS, $x=0.7$, $N=108$, $\omega=5$, $10^7$ steps).} NH: $\eta_{\rm app}=0.211$, 0.036, 4.39, 10.91, 15.93, 11.32, 4.59, 1.000 (LAMMPS) against 0.212, 0.039, 4.26, 10.71, 15.76, 11.28, 4.65, 1.024 (our code) at $\nu_T=1$, 3.5, 4.3, 4.5, 4.7, 4.9, 5.4, 34.6; $K_{\rm app}$ agrees to 1\%. NH chain, Berendsen, CSVR, Langevin and isokinetic: all 33 points agree within about two standard errors (Fig.~\ref{fig:S6}); in particular LAMMPS confirms that Langevin lies 8--12\% below CSVR for $\nu_T\ge12$.

\textit{12--6 LJ ($N=4000$).} Equilibrium inputs from LAMMPS: $c_v=1.988$, $K_T=17.49$, $K_S=30.23$, $\eta_V^\GK=0.470$, $\eta_\perp=0.135$. Resonance positions and theory are listed in the table of Sec.~\ref{sec:robust}; peak height 64 (theory 69), i.e., 119 times $\eta_V^\GK(\omega)$. NPT with \texttt{fix npt} (Martyna--Tobias--Klein, single NH thermostat \texttt{tchain 1}, \texttt{pchain 0} or 3, \texttt{Pdamp}~$=1$): the strain autocorrelation follows the theory with rms deviation 0.01--0.03 for $\nu_T\ge2$ and 0.08--0.10 at $\nu_T\le1$, where the slow thermostat mode needs longer runs. The barostat equation of motion maps on Eq.~(8) with $\nu_P^2/B=V/W$, $W=(N+1)k_BT_0\,\texttt{Pdamp}^2$.

\section{Recommended settings}\label{sec:settings}
\begin{figure}[t]
\includegraphics[width=\columnwidth]{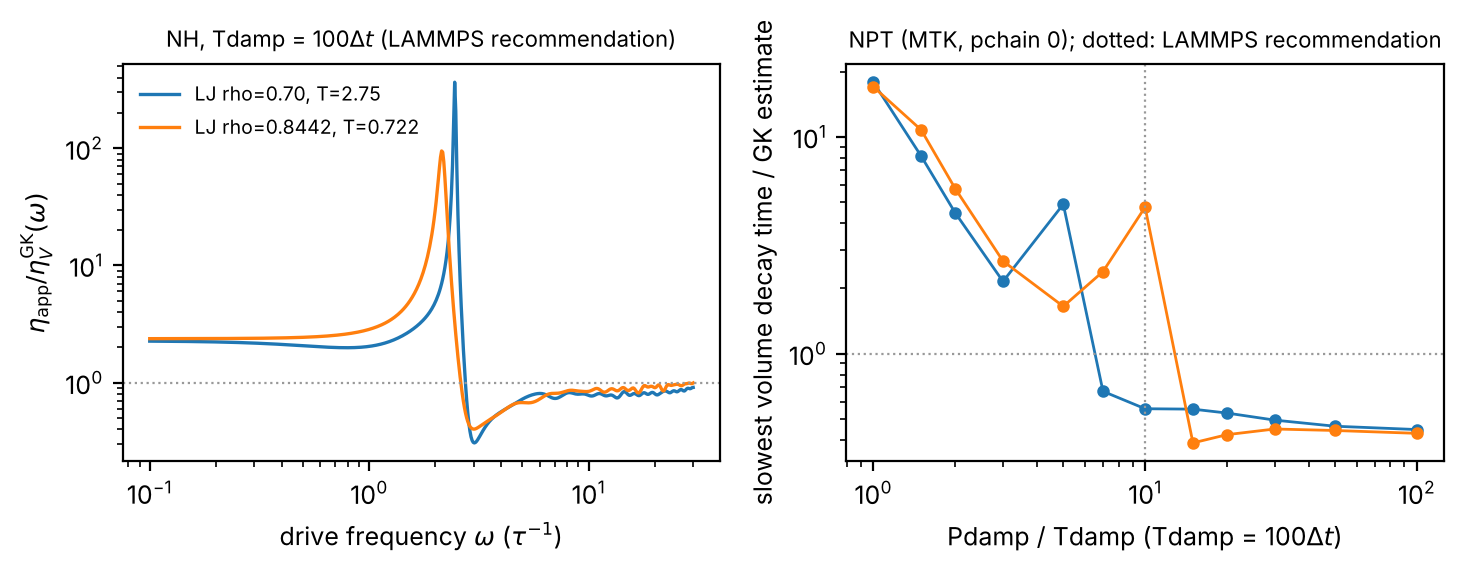}\\[2pt]
\includegraphics[width=\columnwidth]{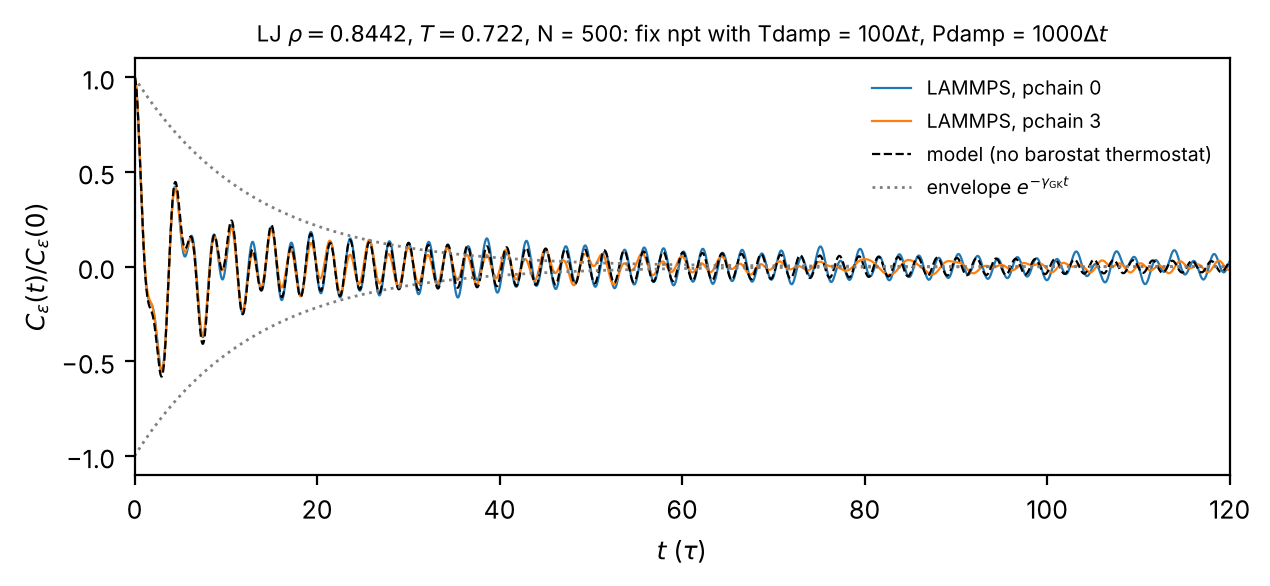}
\caption{Top: theory at LAMMPS's recommended settings (\texttt{Tdamp}~$=100\Delta t$, \texttt{Pdamp}~$=1000\Delta t$, $\Delta t=0.005$) for two LJ states. (a) $\eta_{\rm app}/\eta_V^\GK(\omega)$ against drive frequency. (b) Slowest decay time of the volume modes relative to $1/\gamma_\GK$ against \texttt{Pdamp}/\texttt{Tdamp}; dotted line: the recommended ratio 10. Bottom: LAMMPS NPT at these settings, LJ near the triple point: strain autocorrelation without (\texttt{pchain 0}) and with (\texttt{pchain 3}, default) a thermostat on the barostat, the theory without barostat thermostat (dashed), and the envelope expected from $\eta_V^\GK$ (dotted).}
\label{fig:S3}
\end{figure}

LAMMPS recommends damping times of about 100 time steps for the thermostat and 1000 for the barostat; with the default LJ time step $0.005\tau$ these are $\texttt{Tdamp}=0.5$ ($\nu_T=2$) and $\texttt{Pdamp}=5$. Figure~\ref{fig:S3} evaluates the theory for two LJ states at these settings: 12--6 LJ at $n=0.7$, $T=2.75$ and near the triple point, $n=0.8442$, $T=0.722$ ($c_v=2.63$, $K_T=15.0$, $K_S=28.2$, $\eta_V^\GK=0.99$, from equilibrium runs with $N=500$). (a) In cyclic compression the resonance falls at a drive period of 2.6--2.9$\tau$, and $\eta_{\rm app}$ differs from $\eta_V^\GK(\omega)$ by more than 20\% for all $\omega\lesssim6.5$ (triple point) or $\lesssim21$ ($T=2.75$). This panel is a prediction of the theory. (b) In NPT the triple-point liquid has $\Omega/\omega_S=0.91$, on the crossing, and its slowest volume mode decays 4.7 times more slowly than $\gamma_\GK$. Figure~\ref{fig:S3} (bottom) checks this directly in LAMMPS ($N=500$, 5000$\tau$, single NH thermostat, \texttt{tchain 1}): the strain autocorrelation follows the theory with rms deviation 0.022, and 0.033 with the LAMMPS default thermostat on the barostat (\texttt{pchain 3}), which therefore does not remove the effect. The volume variance equals the NPT value (ratio 0.99 and 1.01).

\section{Other thermostats}\label{sec:thermostats}
\begin{figure}[t]
\includegraphics[width=0.9\columnwidth]{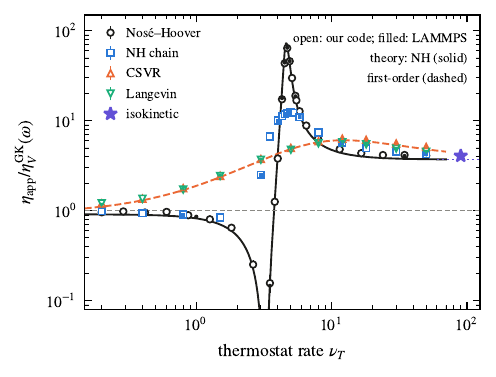}
\caption{Different thermostats on the same system (SS, $x=0.7$, $\omega=5$): Nos\'e--Hoover, Nos\'e--Hoover chain (length 3), stochastic velocity rescaling (CSVR), Langevin, and the isokinetic constraint (star, plotted at the right edge); open symbols our code, filled LAMMPS. Lines: theory with the NH (solid), first-order (dashed) and isokinetic (dotted) thermostat terms.}
\label{fig:S6}
\end{figure}

Figure~\ref{fig:S6} repeats the scan of Fig.~1 with four other schemes, in our code (open symbols) and with LAMMPS's own implementations (filled); the two agree within statistical error for every scheme (Sec.~\ref{sec:lammps}). CSVR and Langevin dynamics, which relax the kinetic temperature at the same rate, coincide for $\nu_T\lesssim8$ and follow the first-order prediction, $\Theta=\frac32\nu_T$, to within 10\%. At stronger coupling Langevin lies up to 12\% below CSVR, the only direct effect of the friction on particle trajectories that we detect. Their bias reaches 6 times the GK value at $\nu_T\approx12$, beyond the fast-exchange estimate $\frac23c_v\omega=8.7$ because the exchange is not instantaneous; the full theory places this maximum at 12.4. For spline LJ at four densities, where $K_S-K_T$ varies by a factor of 24, the measured maximum excess with CSVR equals $(K_S-K_T)/2\omega$ to within 9\% (Table~\ref{tab:ljstates}). The bias also vanishes more slowly at weak coupling than the NH bias: the theory gives a deviation linear in $\nu_T$ for a first-order thermostat, already $+21\%$ at $\nu_T/\omega=0.04$ (MD: $+20\%$), but quadratic for NH, $-0.4\%$ at the same coupling. A Nos\'e--Hoover chain behaves like NH far from resonance, but its second variable fluctuates with an amplitude of order $\nu_T$, independent of $N$, and damps the NH oscillation; the sharp peak becomes a broad maximum of 12 times the GK value over $\nu_T/\nu_T^*\approx0.85$--1.25. At strong coupling every scheme approaches the isokinetic value, the first-order schemes only slowly (still 10--25\% above it at $\nu_T=50$). The Berendsen thermostat agrees with CSVR for $\nu_T\le3$, but at stronger coupling its long runs develop the flying-ice-cube instability (Sec.~\ref{sec:robust}) and are excluded.

Under driving, Nos\'e--Hoover holds $\langle T\rangle=T_0$ exactly, since the time average of $\dot\xi=\nu_T^2(T/T_0-1)$ vanishes in a steady state. The chain does not: its first variable obeys $\dot\xi_1=\nu_T^2(T/T_0-1)-\xi_1\xi_2$, so $\langle T/T_0-1\rangle=\langle\xi_1\xi_2\rangle/\nu_T^2$. In our driven runs ($\zeta=0.01$) the chain runs 0.15--0.44\% warm, and the first-order schemes, which remove heat in proportion to $T-T_0$, run 0.1--1\% warm, most at weak coupling.

\begin{figure}[t]
\includegraphics[width=\columnwidth]{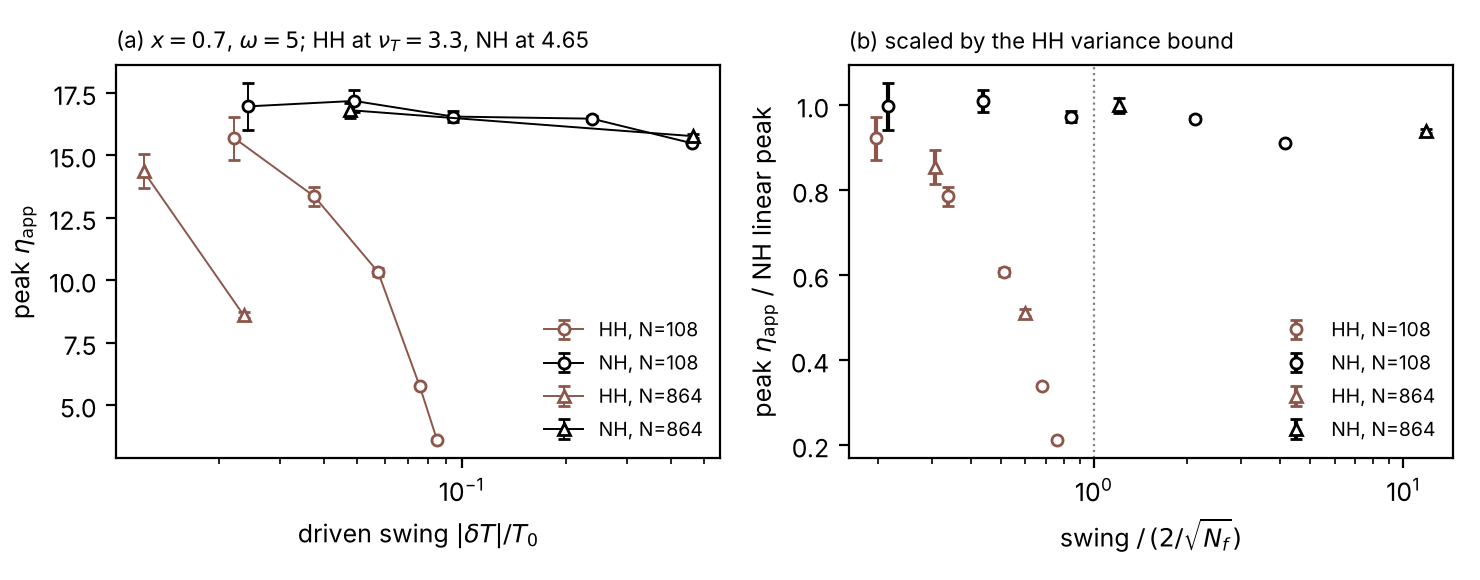}
\caption{Hoover--Holian (HH) vs Nos\'e--Hoover (NH) at their resonance peaks (SS, $x=0.7$, $\omega=5$; HH at $\nu_T=3.3$, NH at 4.65). (a) Peak $\eta_{\rm app}$ against the measured driven temperature swing. (b) The same, scaled by the NH linear peak and by the HH bound $2/\sqrt{N_f}$.}
\label{fig:S7}
\end{figure}

\textit{Hoover--Holian kinetic-moments thermostat.} The thermostat of Hoover and Holian \cite{HooverHolian1996} controls the first two moments of the kinetic energy $K$, with $k=K/K_0$ and $N_f=3N-3$:
$\dot{\bm p}_i=\bm F_i-\dot\epsilon\bm p_i-(\zeta+\chi k)\bm p_i$, $\dot\zeta=\nu_T^2(k-1)$, $\dot\chi=\nu_T^2k(k-1-2/N_f)$. Linearizing about $k=1$, $\dot\chi\approx(1-2/N_f)\nu_T^2\,\delta k$ and the friction is $\zeta+\chi$, so in linear response it is NH with $\nu_{\rm eff}=\nu_T(2-2/N_f)^{1/2}$: the resonance moves to $\nu_T=\nu_T^*/\sqrt2=3.29$ (SS $x=0.7$, $\omega=5$). MD at small amplitude places it at 3.30--3.35. The mean temperature is exact under driving ($\langle T\rangle/T_0=0.99997$--1.00000). Averaging the $\chi$ equation over a steady state, however, gives $\langle(\delta T/T_0)^2\rangle=2/N_f$ exactly, driven part included, so the amplitude of the driven temperature swing cannot exceed $2/\sqrt{N_f}$ (0.11 at $N=108$, 0.04 at $N=864$). Near the resonance the thermostat enforces this bound and suppresses the peak (Fig.~\ref{fig:S7}): from 15.7 at a swing of 0.022 to 3.6 at 0.085 ($N=108$), while NH stays at 15.5--17 up to a swing of 0.46. Scaled by the bound, the data for $N=108$ and 864 fall on one curve. The kinetic-moments thermostat therefore does not remove the artifact; it replaces the resonance by a result that depends on amplitude and system size.


\section{Barostat ring-down}\label{sec:ringdown}
Protocol, fit and the damped-oscillator solution are in End Matter~C. Additional details: NVT burn-in at fixed volume (20 time units; it fixes $P_0$) and NPT equilibration (50 time units) precede the kicks; the antisymmetric responses $[q(+)-q(-)]/2\theta_0$ of $\theta=\ln(V/V_S)$, $P$, $T$ and $u$ are all recorded; ring-down windows are 50, 30 and 20 time units for $\nu_P=5$, 7.07 and 10. A 10-block jackknife underestimated one error bar by a factor of 3, so we use 20 blocks, which agree with the bootstrap. Moving the fit start between $t=0.5$ and 4, or adding a slowly relaxing term $De^{-t/\tau}$ to the fit, changes $\eta$ by less than its error, except at $t\ge4$ and $\omega=10$ (+7\%, where little signal remains).

\begin{table}[b]
\caption{Ring-down results, SS $x=0.7$, $N=108$, $\theta_0=0.03$ unless noted. $K$ from the ring frequency ($K_S=55.9$, $K_T=44.6$). Forced: cyclic compression with NH at $\nu_T=0.2$, mean over $\zeta=0.003$--0.02. NH on: $\omega=5$, 200 kicks.}
\label{tab:ringdown}
\begin{ruledtabular}\footnotesize\setlength{\tabcolsep}{2pt}
\begin{tabular}{lccccc}
$\omega$ & $\Delta t$ & kicks & $\eta$ & $K$ & thermostat\\
\hline
10.0 & 0.001 & 200 & $0.255\pm0.019$ & 56.3 & off\\
10.0 & 0.001 & 1000 & $0.240\pm0.010$ & 56.6 & off\\
10.0 & 0.0005 & 1000 & $0.226\pm0.008$ & 56.2 & off\\
10.0 & 0.00025 & 1000 & $0.229\pm0.006$ & 56.5 & off\\
10.0 & 0.00025 & 400 & $0.220\pm0.011$ & 56.5 & off\\
\multicolumn{3}{l}{$\omega=10$, weighted mean} & $0.231\pm0.004$ & & \\
\multicolumn{6}{l}{\quad forced $0.216\pm0.001$; Hoover \textit{et al.} $0.22\pm0.01$; GK 0.239}\\
7.1 & 0.001 & 200 & $0.242\pm0.017$ & 56.3 & off\\
5.0 & 0.001 & 200 & $0.263\pm0.016$ & 56.3 & off\\
5.0 & 0.001 & 200 & $0.257\pm0.007$ & 56.0 & off ($\theta_0=0.06$)\\
5.0 & 0.00025 & 400 & $0.256\pm0.010$ & 56.2 & off\\
\multicolumn{3}{l}{$\omega=5$, weighted mean} & $0.257\pm0.006$ & & \\
\multicolumn{6}{l}{\quad forced $0.239\pm0.004$; GK 0.245}\\
\multicolumn{6}{l}{NH on, $\nu_T=1$, 3, 4.65, 8: 0.214, 0.047, 0.222, 1.32}\\
\multicolumn{6}{l}{\quad theory (End Matter A): 0.200, 0.024, 0.224, 1.22}\\
\end{tabular}
\end{ruledtabular}
\end{table}

\textit{Results} (Table~\ref{tab:ringdown}). The ring frequency always gives $K\approx K_S$, not $K_T$: without a thermostat the oscillation is adiabatic. Time step, step size ($\theta_0=0.03$ and 0.06) and number of kicks do not change $\eta$ beyond its error. With NH on during the ring-down the result follows the theory, including the near-zero damping at $\nu_T=3$; at $\nu_T=4.65$ the response contains two modes of similar weight, and the one-mode fit picks the upper one (Holian's two-parameter form gives 0.59 there).

\textit{Forced oscillator and the 1980 protocol.} Cyclic compression with weak NH ($\nu_T=0.2$) gives, at $\omega=10$, $\eta_{\rm app}=0.210\pm0.003$, $0.221\pm0.003$, $0.213\pm0.003$ and $0.216\pm0.002$ for $\zeta=0.003$, 0.005, 0.01 and 0.02, and at $\omega=5$, $0.247\pm0.007$ ($\zeta=0.003$) and 0.235--0.241 ($\zeta=0.01$): no dependence on amplitude. With the protocol of Hoover \textit{et al.} \cite{Hoover1980} (no thermostat inside a cycle, energy reset to the equilibrium value at the end of each cycle, $L/L_0=1+\zeta\sin\omega t$, $2\pi/\omega\Delta t$ from their Table I) we obtain $0.227\pm0.009$ ($N=108$, $\omega=10$, $\zeta=0.02$, 500 cycles; theirs: $0.22\pm0.01$), $0.211\pm0.004$ (same, 2000 cycles), $0.216\pm0.006$ ($N=32$, $\omega=10$; theirs: $0.22\pm0.02$) and $0.241\pm0.014$ ($N=32$, $\omega=5$; theirs: $0.24\pm0.03$). The ring-down is about 7\% above the forced oscillator at both frequencies (3--4 standard errors); GK lies within this spread. The cause is not identified.

\textit{Fixed-volume check.} With the barostat off ($\nu_P=0$) the pressure after the step relaxes from the affine modulus to the adiabatic one: MD 62.95 and 55.92 (theory 62.2 and $K_S=55.80$). The kinetic temperature first drops by $-\frac23T_0\theta_0$ (the affine scaling of the momenta) and then settles at $-2.13\,\theta_0$, against $-T_0\beta\theta_0/(nc_v)=-2.09\,\theta_0$ from Eq.~(4); with $P$ in place of $T\beta$ it would be $-5.13\,\theta_0$.

\section{Code for the theory curve of Fig.~1}\label{sec:code}
The theory line of Fig.~1 of the main text uses equilibrium input only: the constants of Table~\ref{tab:thermo} and the two NVE correlation functions of Sec.~\ref{sec:inputs}. Nothing is fitted to the driven runs. The complete program, its input file, the correlation data and a plotting script are in the data package; the parts that carry the physics are listed here.
\begin{lstlisting}
! Solves Eqs. (10)-(12) of the End Matter at s = i w, theta = 1:
!  (3/2) i w T = -T0 i w - Theta T + k X ;  i w u = -a_c i w - k X
!  X = u - c_U T - g theta ;  P' = n T - n T0 theta + A_u u + A_theta theta
!  M = -P'/theta, eta_app = Im M / w, K_app = Re M
! Theta = 3 nu_T^2/(i w) (Nose-Hoover); Theta -> infinity (isokinetic)
! k(w) = (3/(2 c_v)) [1/phi_hat(w) - i w], phi(t) = <dT(t)dT(0)>/<dT^2> (NVE)
! eta_V^GK(w) = (V/T0) int_0^tmax <dP(t)dP(0)> cos(w t) dt

  ! phi_hat(w) and eta_V^GK(w) by the trapezoid rule
  do i = 1, nrow - 1
     dt = t(i+1) - t(i)
     phihat = phihat + 0.5_dp*dt*( phi(i)*exp(-ci*omega*t(i)) &
                    + phi(i+1)*exp(-ci*omega*t(i+1)) )
     gk = gk + 0.5_dp*dt*( cP(i)*cos(omega*t(i)) &
                    + cP(i+1)*cos(omega*t(i+1)) )
  end do
  gk = (Npart/n)/T0*gk
  k  = 1.5_dp/c_v*(1.0_dp/phihat - ci*omega)

  ! M = -P' for theta = 1, in four steps (identical to
  ! solving the two linear equations for T and u)
  function modulus(Theta, isokinetic) result(Mo)
    complex(dp), intent(in) :: Theta
    logical, intent(in) :: isokinetic
    complex(dp) :: Mo, r, c, Tk, X
    real(dp) :: beta, K_T
    beta = n + A_u*c_U             ! (dP/dT)_V
    K_T  = n*T0 - A_u*g - A_theta  ! isothermal modulus
    r = ci*omega/(ci*omega + k)    ! 1. lag of u (r = 1 - q)
    c = 1.5_dp + (1.0_dp - r)*c_U  ! 2. c(w), Eq. (12)
    ! 3. kinetic temperature, Eq. (12)
    if (isokinetic) then
       Tk = (0.0_dp, 0.0_dp)
    else
       Tk = -ci*omega*(T0 + (1.0_dp - r)*(a_c + g)) &
            / (ci*omega*c + Theta)
    end if
    ! 4. lag X, then M = -P' = K_T - beta*T - A_u*X
    X  = -r*(a_c + g + c_U*Tk)
    Mo = K_T - beta*Tk - A_u*X
  end function modulus
\end{lstlisting}
For SS at $x=0.7$ and $\omega=5$ the program gives $\eta_V^\GK(\omega)=0.2453$, $k(\omega)=16.81+1.50i$, a peak $\eta_{\rm app}/\eta_V^\GK=73.6$ at $\nu_T=4.62$, and $3.70$ in the isokinetic limit.

\bibliography{refs}